\documentclass[%
 reprint,
superscriptaddress,
preprintnumbers,
 amsmath,amssymb,
 aps,
prd,
floatfix,
]{revtex4-2}

\usepackage{graphicx}
\usepackage{dcolumn}
\usepackage{bm}
\usepackage{blindtext}
\usepackage{subcaption}
\usepackage{hyperref}
\usepackage{float}
\usepackage{multirow}

\begin{document}

\preprint{FERMILAB-PUB-26-0775-PPD}

\title{Impact of nuclear cluster emission on the hadronic final state in charged-current quasi-elastic neutrino-argon interactions}

\author{Anna Beever}
\thanks{albeever1@sheffield.ac.uk}
\affiliation{School of Mathematical and Physical Sciences, University of Sheffield, United Kingdom}
\author{Thomas Peacock}
\affiliation{School of Mathematical and Physical Sciences, University of Sheffield, United Kingdom}
\author{Sara Bolognesi}
\affiliation{IRFU, CEA, Universit\'{e} Paris-Saclay, F-91191 Gif-sur-Yvette, France}
\author{Jean-Christophe David}
\affiliation{IRFU, CEA, Universit\'{e} Paris-Saclay, F-91191 Gif-sur-Yvette, France}
\author{Rwik Dharmapal Banerjee}
\affiliation{Institute of Theoretical Physics, University of Wroc{\l}aw, plac Maxa Borna 9, 50-204 Wroc{\l}aw, Poland}
\author{Kajetan Niewczas}
\affiliation{\'{E}cole polytechnique, IN2P3-CNRS, Laboratoire Leprince-Ringuet, F-91120 Palaiseau, France}
\affiliation{Department of Physics and Astronomy, Ghent University, Proeftuinstraat 86, B-9000 Gent, Belgium}
\author{Vishvas Pandey}
\affiliation{Fermi National Accelerator Laboratory, Batavia, IL 60510, USA}
\author{Hemant Prasad}
\affiliation{Institute of Theoretical Physics, University of Wroc{\l}aw, plac Maxa Borna 9, 50-204 Wroc{\l}aw, Poland}
\author{Rhiannon Smith-Jones}
\affiliation{School of Mathematical and Physical Sciences, University of Sheffield}
\author{Patrick Stowell}
\affiliation{School of Mathematical and Physical Sciences, University of Sheffield}

\date{\today}

\begin{abstract}

    We study Final-State Interactions (FSI) in charged-current quasi-elastic $\nu_\mu$ interactions with argon nuclei by interfacing the INCL intranuclear cascade and ABLA de-excitation models with the NuWro neutrino event generator, and compare their predictions to the native NuWro cascade on an event-by-event basis. We find that at the neutrino energies expected at both the Deep Underground Neutrino Experiment (DUNE) and the Short-Baseline Near Detector (SBND), INCL+ABLA predicts emission of light nuclear fragments such as deuterons, tritons, $^3$He nuclei and $\alpha$ particles from both cascade coalescence and nuclear de-excitation. These fragments have non-trivial production rates and momenta, in more than 16\% of events carrying more than 2\% of the neutrino energy in Monte Carlo simulations. Comparisons with NuWro FSI show large model disagreements in particle type, multiplicity and momentum. This underscores the need for measurements to constrain the modelling of these FSI effects.

\end{abstract}

\maketitle

\section{\label{introduction}Introduction} 

    Neutrino physics is entering the precision era, where systematic uncertainties dominate over statistical uncertainty. The upcoming long-baseline neutrino oscillation experiments Hyper-Kamiokande and DUNE will comprehensively measure neutrino oscillation parameters, determining whether there is CP-violation in the lepton sector, measuring the neutrino mass ordering, and searching for physics beyond the Standard Model \cite{abi_deep_2020, abi_long-baseline_2020, proto-collaboration_hyper-kamiokande_2018, kamiokande_collaboration_sensitivity_2025}. One of the most important and most complex systematic uncertainties is the modelling of neutrino-nucleus interactions. As statistical uncertainties decrease, this modelling becomes crucial for unbiased and robust results. 

    In accelerator-based neutrino experiments the energy of the incoming neutrino is not known a priori and must be reconstructed based on the observed interaction products in the detector. Since the neutrino interacts with a medium-mass nucleus such as carbon, oxygen, or argon, this requires accurate modelling of the nuclear effects between the initial neutrino vertex and particles emerging from the nucleus, which are not well-understood or constrained \cite{alvarez-ruso_nustec_2018, furmanski_nustec_2026}. In particular, variations in modelling of Final-State Interactions (FSI) can alter the reconstructed neutrino energy spectra by a comparable amount to oscillation effects, mimicking the physics these experiments aim to measure \cite{liu_role_2026}. 

    There remain processes within nuclear physics that are not yet widely incorporated into neutrino-nucleus FSI models. Cascade coalescence can result in the emission of light nuclei, such as deuterons, tritons, $^3$He nuclei and $\alpha$ particles, during intranuclear cascades in particle spallation reactions with a range of projectile energies and target masses \cite{herbach_charged-particle_2006, boudard_new_2013}. Detailed descriptions of de-excitation of the remaining nuclear remnant is gaining traction in accelerator-based neutrino experiments, with several de-excitation models starting to be incorporated into neutrino experiment Monte Carlo modelling \cite{abe_benchmarks_2025}. Including these processes in simulations of FSI following a neutrino interaction has been shown to significantly affect the predicted final-state particles and their energy spectra in Monte Carlo studies of neutrino interactions on carbon \cite{ershova_study_2022, ershova_role_2023}.
    
    Predictions for the impact of cascade coalescence and de-excitation for neutrino interactions with argon nuclei are also vital. Liquid argon time projection chambers (LArTPCs) are the detector technology of DUNE \cite{abi_volume_2020}, as well as current-generation Short-Baseline Neutrino (SBN) program experiments SBND, MicroBooNE and ICARUS \cite{acciarri_proposal_2015}. With the wide-band neutrino energy spectra at both DUNE and the SBN program, precise energy reconstruction is needed to retain shape information. Liquid argon has low particle detection thresholds, enabling this precision if we have good knowledge of the particles that make up the final state. In this regime a good understanding of cascade coalescence and de-excitation is crucial. Charged-Current Quasi-Elastic (CCQE) interactions constitute around 20\% of the DUNE near detector flux, and around 40\% of the high-statistics neutrino-argon dataset currently being recorded by SBND. Understanding the potential impacts of these nuclear physics processes on this relatively simple model topology is a crucial first step towards measuring and constraining their effect across a wider range of interaction channels to support the broader physics goals of the DUNE program.
    
    In this paper we extend the work of Ref. \cite{ershova_study_2022, ershova_role_2023}, using the NuWro neutrino event generator \cite{golan_nuwro_2012} coupled to the Li\`ege Intranuclear Cascade Model (INCL) \cite{boudard_intranuclear_2002} and the de-excitation model ABLA \cite{filges_joint_2008, rodriguez-sanchez_exploring_2025} to simulate FSI for $\nu_\mu$ CCQE interactions on argon nuclei in the DUNE near detector flux \cite{abi_deep_2020} and the SBND flux \cite{abratenko_sampling_2026, acciarri_measurements_2026}. Initial studies comparing INCL to other intranuclear cascade models in the MicroBooNE flux predicted deuteron emission in particular could be significant \cite{nikolakopoulos_final-state_2024}. We explore this further, including a full treatment of interactions with short-range correlated (SRC) pairs of nucleons at the vertex and analysing the nuclear cluster emission spectra. This paper is organised as follows: Section \ref{sect:models} introduces the NuWro, INCL and ABLA models. For interactions in the DUNE near detector flux, Section \ref{sect:channels} compares the predictions of NuWro with NuWro+INCL+ABLA for events with and without SRC pairs, focusing on the momentum of the leading proton. Section \ref{sect:spectra} studies the production of nucleons and nuclear clusters, highlighting the new processes from INCL+ABLA. Section \ref{sect:nue} analyses the energy sharing into different final-state particles, and the impact of key assumptions on these conclusions. In Section \ref{sect:SBND} we repeat the studies of Section \ref{sect:nue} for the SBND flux, exploring how SBND data could help constrain these processes. Finally Section \ref{sect:discussion} explores the key impacts of our results, with our conclusions in Section \ref{sect:conclusion}.

    \begin{figure*}[]
        \centering
        \includegraphics[width=\linewidth]{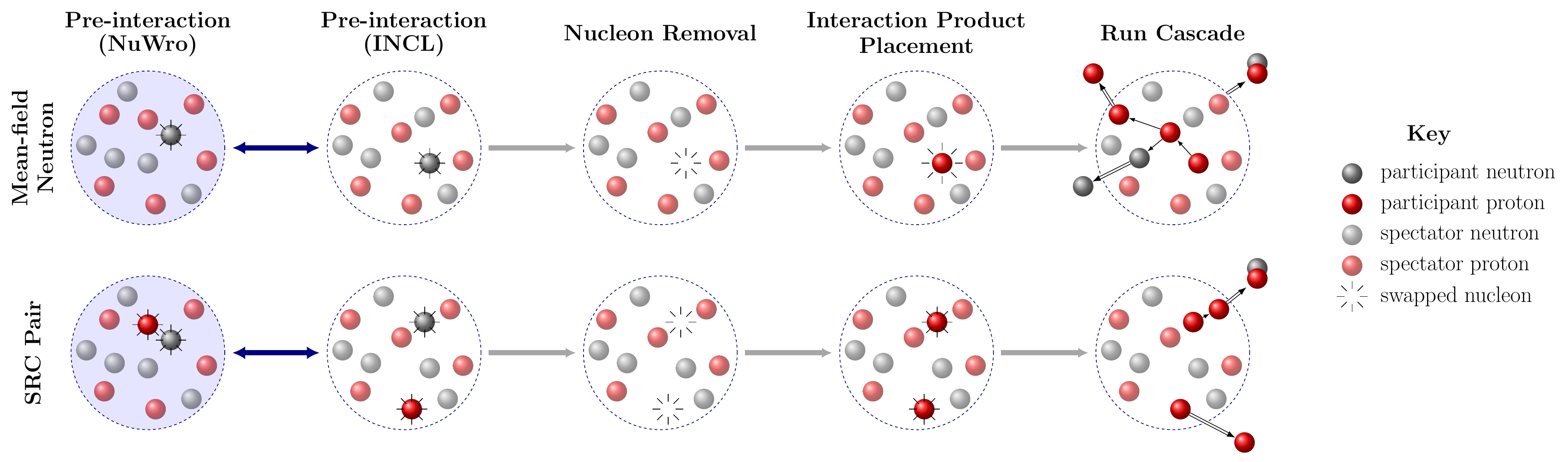}
        \caption{Schematic of the NuWro-INCL interface for CCQE neutrino interactions with one nucleon (top row), and an SRC pair (bottom row). The NuWro nucleus is in light blue on the left-hand side, with the struck nucleon(s) highlighted with spokes, and spectator neutrons in grey and spectator protons in red. Next the INCL nucleus with the selected struck nucleons is shown. These are removed from the nucleus, and replaced with the outgoing vertex products from NuWro. Finally, the INCL intranuclear cascade runs FSI followed by ABLA de-excitation.}
        \label{fig:diagramCCQEandSRC}
    \end{figure*}

\section{\label{sect:models}Models}
        
\subsection{The NuWro event generator}

    NuWro is a lepton-nucleus Monte-Carlo event generator \cite{nuwro_github}. It can simulate neutral- and charged-current neutrino-nucleus interactions with neutrino energies ranging from a few hundred MeV to several TeV. 
    Neutrino interactions with nuclei are modelled using the impulse approximation (IA): an initial interaction with a single, quasi-free struck nucleon, followed by final-state interactions with the surrounding spectator nucleons. Monte Carlo neutrino generators typically implement this as a factorized two-step process, first sampling the primary interaction vertex and then propagating the resulting hadrons through an independent intranuclear cascade model \cite{nikolakopoulos_final-state_2024}. In this work, we focus on the NuWro implementation of CCQE scattering. 
    
    For interactions on argon nuclei, the JLab hole spectral function (SF) \cite{jiang_determination_2022, jiang_determination_2023} is implemented following Ref. \cite{ankowski_spectral_2025};
    $\sim$80\% of events are mean-field interactions, with the missing momentum and energy sampled from the mean-field spectral function. The remaining $\sim$20\% of events are correlated events; first the momentum and missing energy associated with the struck nucleon are sampled from the correlated spectral function, then the removal energy of the correlated nucleon is set according to Eq. (5) of Ref. \cite{ankowski_spectral_2025} and the momentum is sampled from the distribution in Eq. (8) of Ref. \cite{ankowski_spectral_2025}.

    Following the initial interaction vertex, NuWro uses a ``space-like" intranuclear cascade. Each interaction product moves through the nucleus, propagating with step size $\Delta x$. With a nuclear density $\rho(x)$ and effective interaction cross-section $\sigma(x)$, the step size can be drawn locally from the probability distribution:
    \begin{equation}
        P(\Delta x) = e^{-\Delta x/\lambda}
    \end{equation}
    where $\lambda$ is the local mean free path. If $\Delta x$ is smaller than the maximum step size 0.2 fm, an interaction occurs, and the resulting particles are then also tracked through the nucleus. If $\Delta x$ is greater than 0.2 fm, the particle propagates by this fixed step. Pauli blocking prevents any interaction that results in a nucleon below the local Fermi momentum $p_F(x)$, in this case the interaction is blocked and the cascade advances. This process repeats until the particle's step exceeds the nuclear radius. At this stage, if it has sufficient energy to escape the nuclear potential, it is added to the post-interaction particle stack. If it does not have sufficient energy to escape, it remains in the nucleus and its energy contributes to nuclear excitation energy. Nuclear de-excitation is not modelled. Between collisions hadrons are assumed to be on-shell and move in straight lines; their separation energy is returned in order to propagate them in the nuclear medium, and subtracted again on exit. The NuWro cascade model is described in-depth in \cite{golan_effects_2012, niewczas_nuclear_2019, prasad_fine-tuning_2026}.

    In this study, we use NuWro v25.11.1 to simulate $1 \times 10 ^ 6$ $\nu_{\mu}$ CCQE interactions with argon nuclei, using the DUNE near detector neutrino flux from Ref. \cite{abi_deep_2020} (capped at 8 GeV). In Section \ref{sect:SBND} we repeat part of the analysis for SBND, simulating $1 \times 10 ^ 6$ $\nu_{\mu}$ CCQE interactions with argon nuclei using the SBND flux \cite{abratenko_sampling_2026, acciarri_measurements_2026}.

    \subsection{\label{sect:INCL}INCL and ABLA}

        The Li\`ege Intranuclear Cascade Model (INCL) simulates the interactions between a projectile baryon, antibaryon, meson or light-ion and a target nucleus \cite{boudard_intranuclear_2002}. The INCL intranuclear cascade is ``time-like" and follows all target nucleons and all interaction products through the entire cascade, until the remnant nucleus approximately reaches thermalisation. Particles are divided into participants and spectators; collisions are forbidden between spectators, but spectators can become participants through participant-spectator collisions. Nucleons move within a constant potential well, where the depth of the well depends on the energy and isospin of the nucleon, and the width depends on the momentum, with a relation such that the well radius is an increasing function of nucleon momentum. The fact that this is at odds with semi-classical models of the nuclear phase-space is discussed in Ref. \cite{boudard_intranuclear_2002}. Pions also move in an average, isospin-dependent potential. 
        
        The INCL cascade has similar principles to the NuWro cascade. Particles within the potential well are on-shell and follow straight-line trajectories with constant momentum until two reach the minimum distance required to interact, or until the particle reaches the border of the potential well. During interactions Pauli blocking is enforced by considering nearby nucleons in a small phase-space volume, which accounts for the depletion of the Fermi sphere during the cascade. At the potential well boundary a particle is emitted if it has kinetic energy larger than the potential barrier, or reflected. Emitted particles do not re-interact. Participant neutrons and protons can be demoted to spectators again if their energy falls below the threshold for neutron emission, or the threshold for proton emission plus two-thirds of the Coulomb barrier, respectively.
    
        A novel feature of INCL in comparison to neutrino event generators is a dynamical phase-space coalescence algorithm that allows for the emission of light nuclei (up to A=8) during the cascade. This is motivated by the comparison with particle multiplicity and energy spectra from neutron- and proton-induced reactions with nuclei covering a large energy range: the International Atomic Energy Agency benchmark of spallation models shows good agreement between INCL (coupled to the de-excitation model ABLA07) and double differential cross-sections for deuteron, triton, $^3$He and $\alpha$ production for target masses from Ni to Bi and incident nucleon energy between 62 MeV and 2.5 GeV  \cite{boudard_new_2013, IAEAintercomparison, leray_results_2011}. In this paper we refer to light nuclei with A$\leq$4 as ``nuclear clusters"; heavier fragments are much rarer and less relevant for DUNE. 
    
        The INCL cascade has a self-determined stopping time that depends on the target mass, after which the nuclear remnant is passed to a de-excitation code. In this work, we use ABLA++ (the C++ version of ABLA07, hereafter referred to as ABLA) \cite{rodriguez-sanchez_exploring_2025}. ABLA models remnant nucleus de-excitation by particle emission, fission or multifragmentation. This stage can produce photons, nucleons, $\Lambda$ particles and nuclear clusters.
        The INCL model is described extensively in Ref. \cite{boudard_intranuclear_2002, boudard_new_2013, mancusi_extension_2014, pedoux_extension_2011}.

        Recently, in Refs. \cite{ershova_study_2022, ershova_role_2023}, NuWro has been coupled to INCL and ABLA. The observability of nuclear clusters as vertex activity was introduced, and the leading proton kinematics characterised and compared to the NuWro FSI model. In this work, we extend the interface and analysis in two ways: first, we consider interactions on an argon target in higher-energy fluxes, given the critical relevance to the upcoming DUNE physics program, and current data from SBND.  In this higher-energy regime with heavier nuclei, FSI modelling effects are likely to play an even larger role. Additionally, we integrate vertices from NuWro with short-range correlated (SRC) pairs of nucleons fully with INCL for the first time. These come from the correlated component of the SF, and in the previous work the sub-leading proton was disregarded. We leave a full analysis of interaction channels beyond CCQE to a future paper.
    
    \subsection{\label{sect:swap}NuWro-INCL interface}

        \begin{figure*}[]
            \centering
            \begin{subfigure}{0.49\textwidth}
                \includegraphics[width=0.9\linewidth]{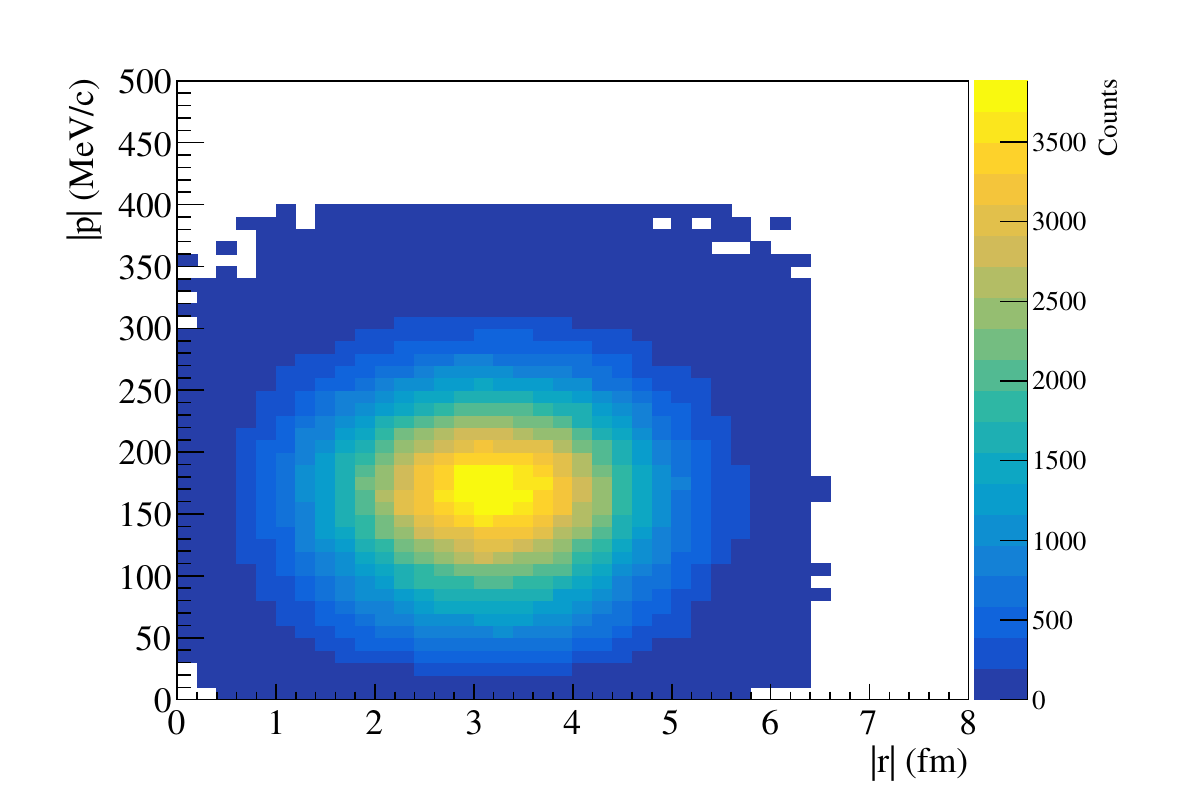} 
                \label{fig:NuWro-PvR-noSRCs}
            \end{subfigure}
            \begin{subfigure}{0.49\textwidth}
                \includegraphics[width=0.9\linewidth]{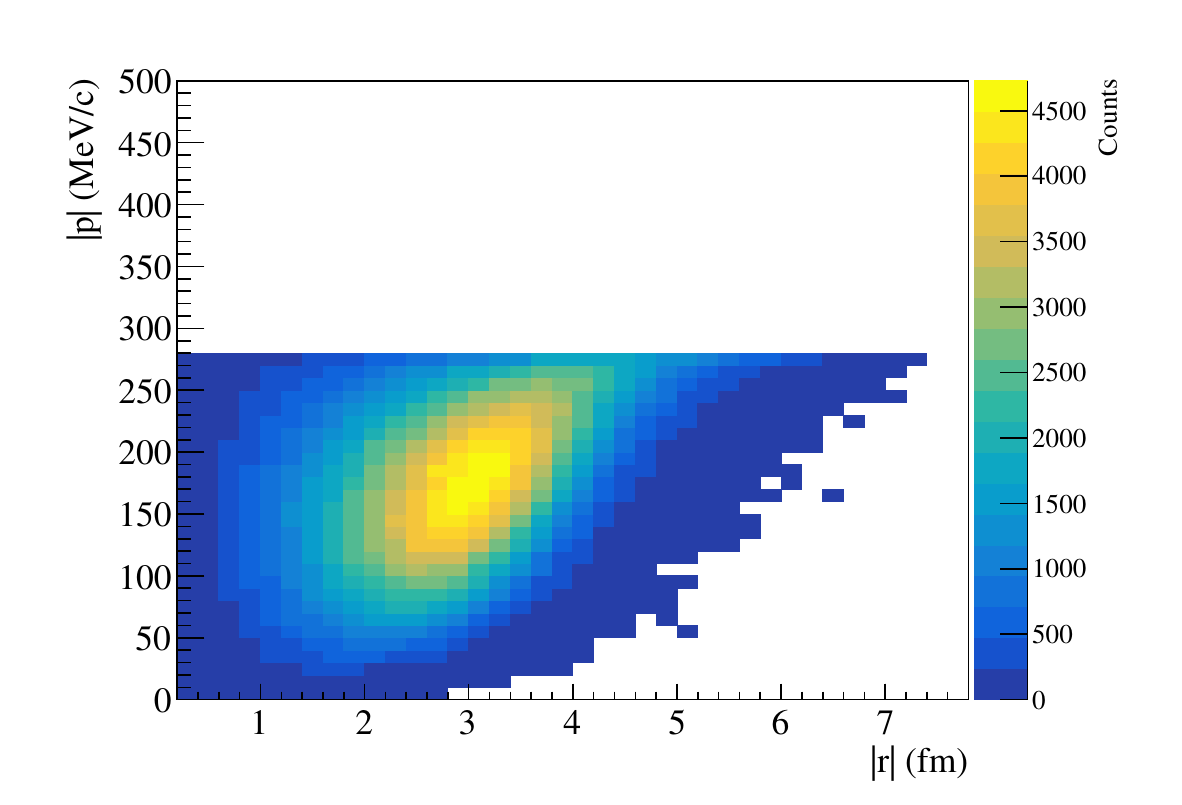}
                \label{fig:INCL-PvR-noSRCs}
            \end{subfigure}
            \begin{subfigure}{0.49\textwidth}
                \includegraphics[width=0.9\linewidth]{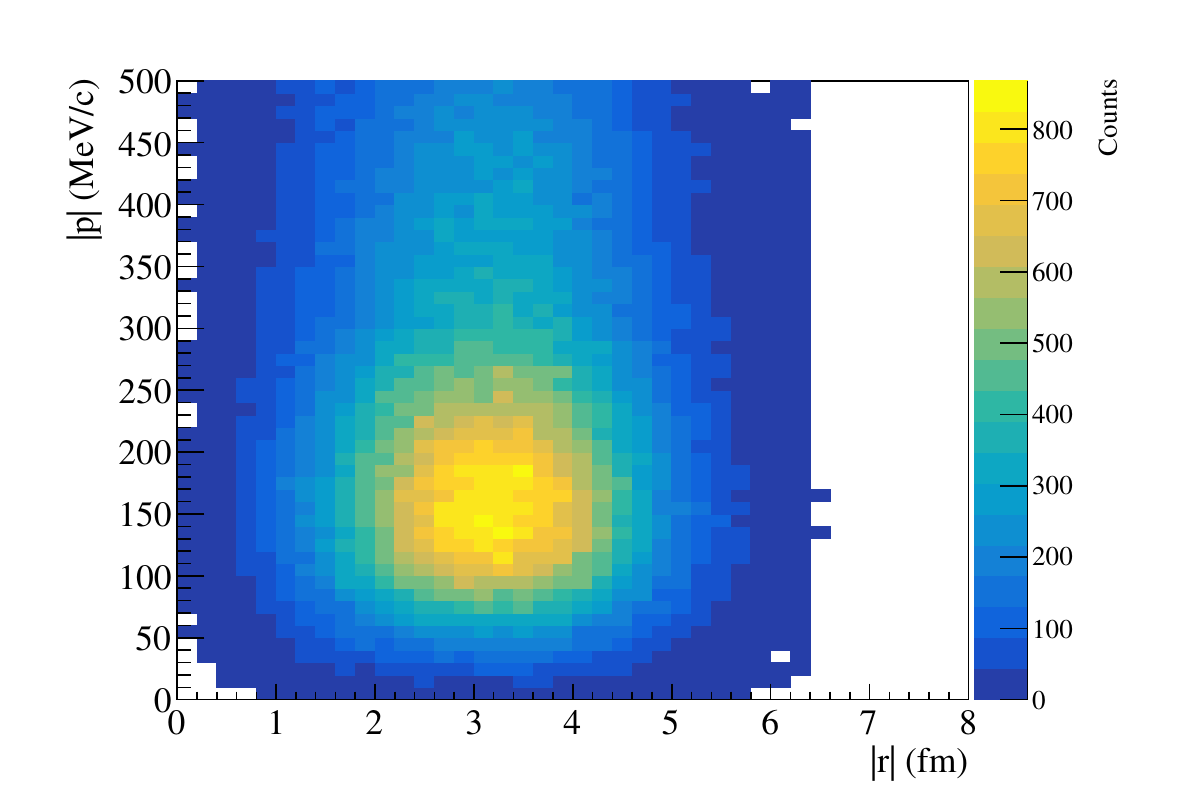} 
                \label{fig:NuWro-PvR-onlySRCs}
            \end{subfigure}
            \begin{subfigure}{0.49\textwidth}
                \includegraphics[width=0.9\linewidth]{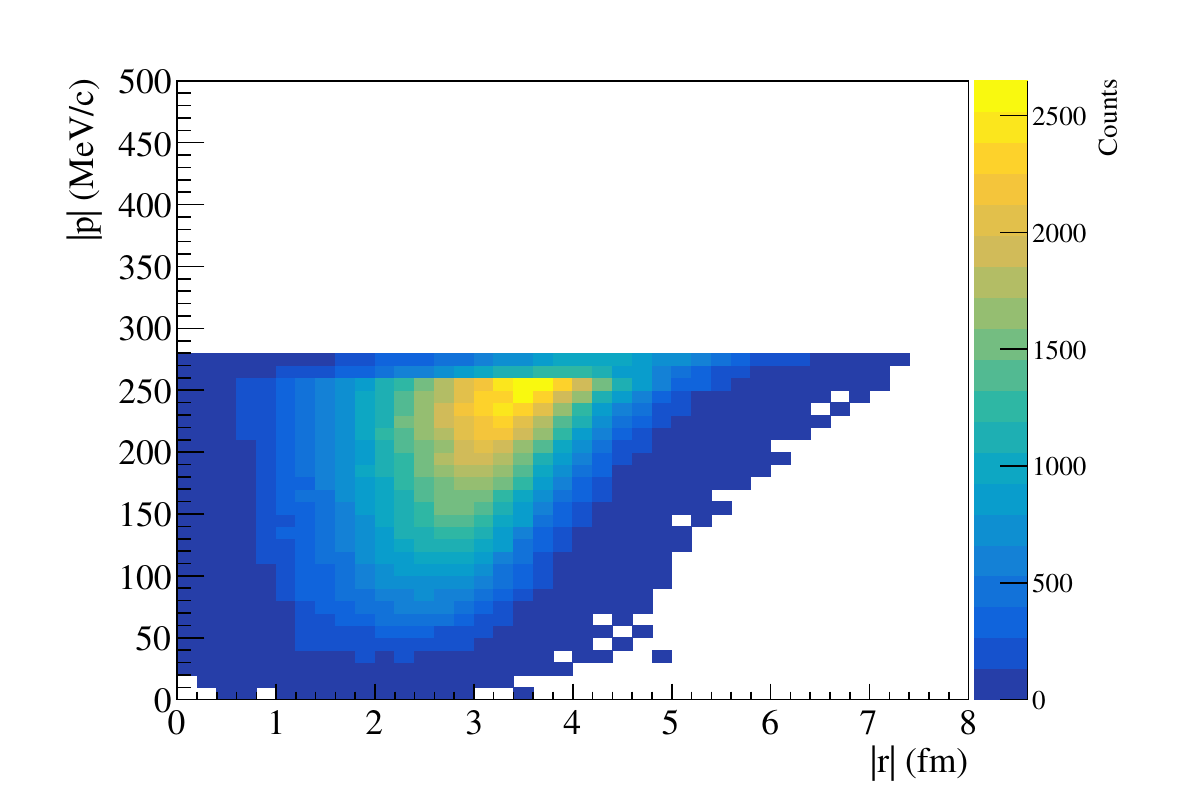}
                \label{fig:INCL-PvR-onlySRCs}
            \end{subfigure}
            \caption{$|\vec{p}|$ - $|\vec{r}|$ correlations for the struck nucleon(s) for NuWro (left) and INCL (right) for events without SRC pairs (top) and events with SRC pairs (bottom).}
            \label{fig:nuclear-distributions}       
        \end{figure*}

        \begin{figure*}[]
            \centering
            \begin{subfigure}{0.48\textwidth}
                \includegraphics[width=0.8\linewidth]{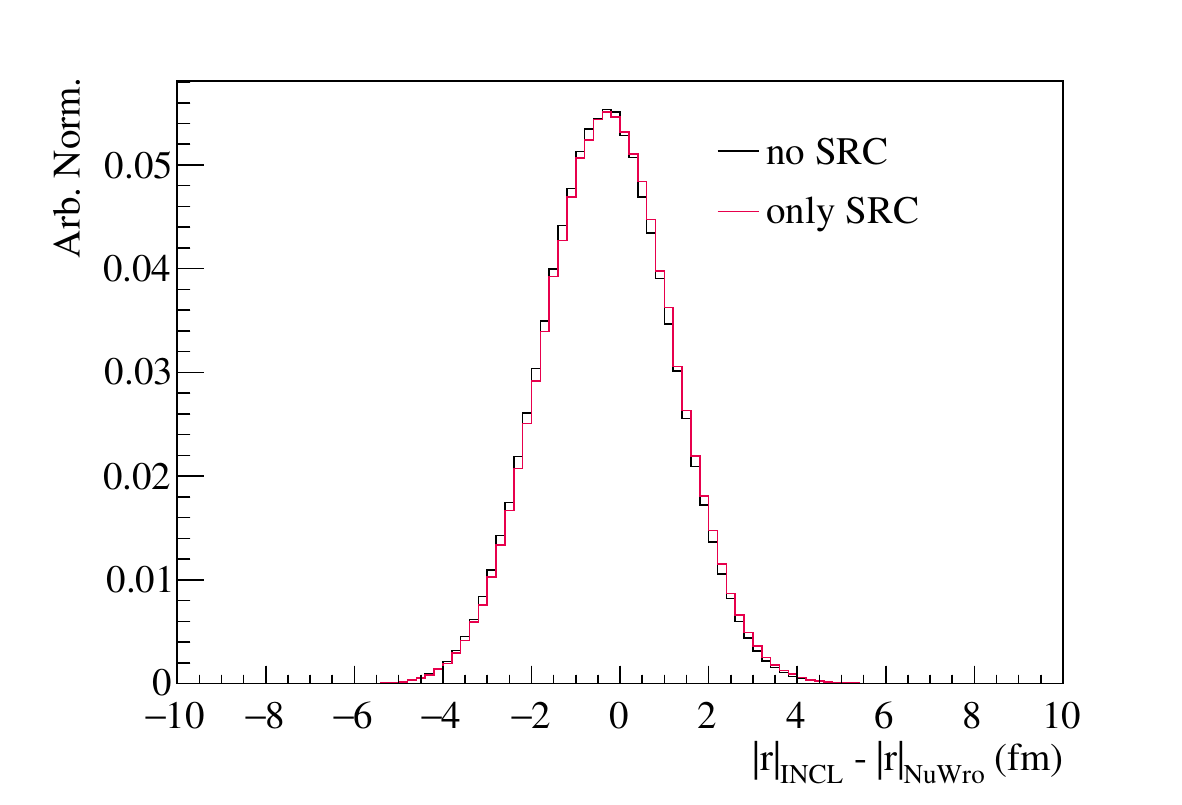}
                \label{fig:bias-R}
            \end{subfigure}
            \hfill
            \begin{subfigure}{0.48\textwidth}
                \includegraphics[width=0.8\linewidth]{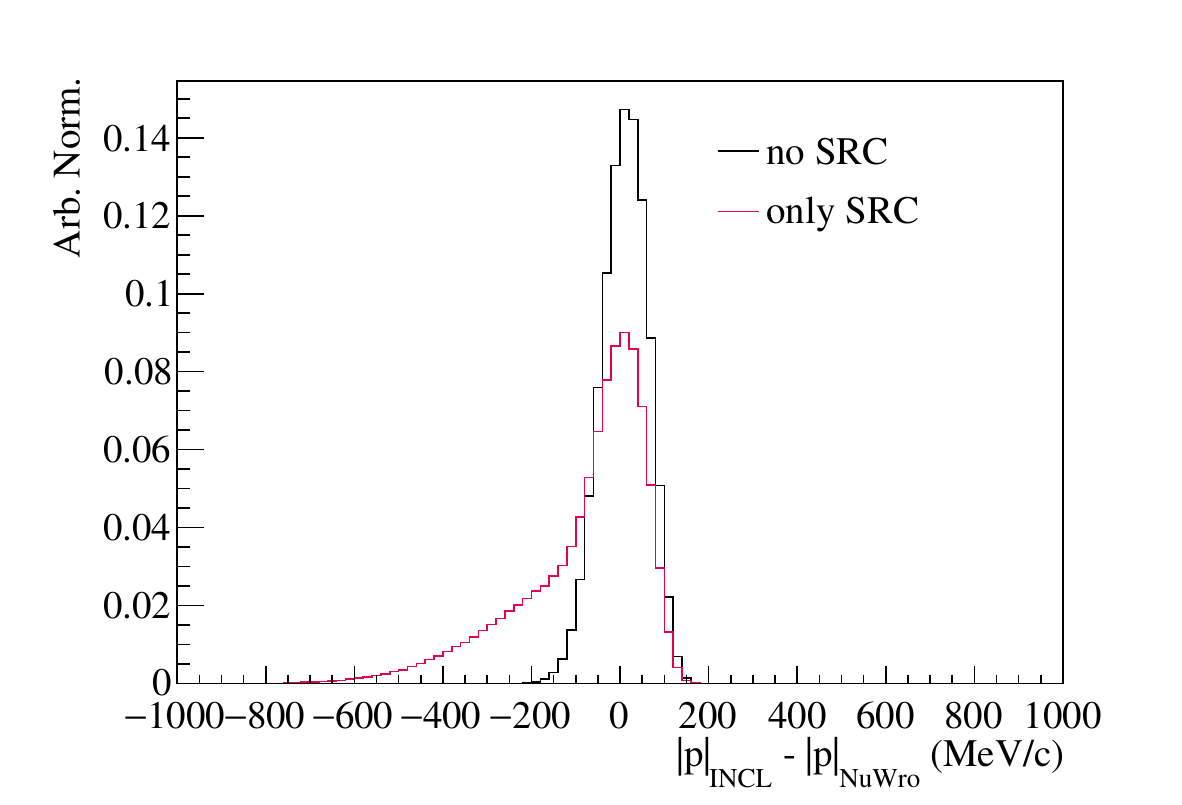} 
                \label{fig:bias-P}
            \end{subfigure}
            \caption{Bias introduced by swapped nucleon(s) in the NuWro-INCL interface. The radial bias (left) and momentum bias (right) are shown separately for one struck neutron and the nucleons from a struck SRC pair. Both distributions are area normalised to highlight shape differences.}
            \label{fig:swap-bias}       
        \end{figure*}

        This work considers $\nu_{\mu}$ CCQE interactions in the DUNE near detector flux, and includes the correlated component of the SF, with vertices involving SRC pairs of nucleons accounting for 17.5\% of the CCQE events. In NuWro, all interactions with SRC nucleon pairs consist of a proton-neutron pair; proton-proton and neutron-neutron pairs are considered negligible as they are much rarer \cite{nguyen_novel_2020}. Therefore INCL is interfaced to NuWro for two cases: firstly one struck neutron, with the same procedure as Ref. \cite{ershova_role_2023}, and secondly a struck proton-neutron pair, which is new in this work. 

        The struck neutron case is illustrated in the top section of Figure \ref{fig:diagramCCQEandSRC}. First, a CCQE neutrino interaction on argon is simulated using NuWro, where the struck mean-field neutron has momentum $\vec{p}$, and the interaction produces an outgoing proton and muon. Then, an argon nucleus is generated in INCL, and the INCL neutron with $|\vec{p}|'$ closest to $|\vec{p}|$ is selected. This is replaced by the NuWro outgoing proton, with momentum adjusted to account for the INCL momentum- and isospin-dependent particle potentials. Then the INCL code simulates cascade FSI, and the ABLA model is used for de-excitation. 

        The struck SRC pair is illustrated in the lower section of Figure \ref{fig:diagramCCQEandSRC}. In NuWro the struck neutron has momentum $\vec{p}$, and a neutrino interacts to produce an outgoing proton, muon, and the correlated proton from the SRC pair, with momentum $\vec{q}$. A nucleus is generated in INCL, and the neutron with $|\vec{p}|'$ closest to $|\vec{p}|$ is swapped for the outgoing proton, as before. Then, the INCL proton with $|\vec{q}|'$ closest to $|\vec{q}|$ is swapped for the NuWro correlated proton. Then the INCL cascade simulates FSI as before. 

        In both cases, the outgoing lepton is added to the final-state particle list in INCL, under the assumption that there are no lepton re-interactions. The same events are also propagated through NuWro FSI in the standard way, to allow comparisons of FSI modelling on an event-by-event basis.

        The matching procedure could introduce biases into predictions using NuWro+INCL due to the patching from one nuclear model to another. We chose to match in $|\vec{p}|$ since the interaction cross-section depends on the momentum of the struck nucleon, so to retain the NuWro interaction physics we should try to keep this consistent between the NuWro and INCL nuclei. On the other hand, the correlations between a nucleon's momentum $\vec{p}$ and the radius of the potential well $R(\vec{p})$ in INCL are an intrinsic part of the model, so the nucleon should be placed into this model consistently; by swapping by momentum we disturb this modelling as little as possible. 
    
        Figure \ref{fig:nuclear-distributions} shows the distribution of radial position $|\vec{r}|$ against the absolute value of momentum $|\vec{p}|$ of the struck nucleons in NuWro compared to INCL when using a momentum-based swap, with interactions with an SRC pair plotted separately. The figure highlights the differences between the two models: in the NuWro SF there is no correlation between $|\vec{p}|$ and $|\vec{r}|$, and the momentum extends well beyond $p_F$ for SRC pairs. In contrast, the INCL model has a strict cut-off at $p_F$ and higher-momentum nucleons live in potential wells with larger radius, so that $|\vec{p}|$ increases with $|\vec{r}|$. The distributions are more similar for events with a single struck neutron, whereas for SRC pairs of nucleons the high-momentum nucleons in NuWro push the INCL nucleon distribution to the $p_F$ ceiling. 
        
        To quantify this, Figure \ref{fig:swap-bias} shows the bias on an event-by-event basis of the swap from the NuWro SF to the INCL model. For the radial distribution the bias introduced centres on zero, which is expected since the swapping method does not depend on the position of the nucleons and so should be distributed randomly across the nucleus. The momentum bias for one struck nucleon also centres on zero, with a significant spread. Since the INCL cascade is ``time-like", nucleon momenta are chosen stochastically when the nucleus is formed, so a nucleon close to the NuWro nucleon momentum is not always guaranteed. This results in a significant distribution width around zero. However the bias is worst for struck SRC pairs: the strict cut-off at the Fermi momentum for INCL nucleons is very different to the long tail above $p_F$ in NuWro coming from SRC pairs. High-momentum nucleons can be swapped at best to nucleons at $p_F$ in the INCL model, and so these events are pushed to smaller initial nucleon momentum. 
        
        This is the main limitation of this study: NuWro and INCL have different nuclear models, and placing a neutrino vertex from NuWro into INCL means imposing the NuWro SF and interaction cross section onto the swapped INCL nucleon. A fully coherent study of neutrino interactions with the INCL model would require INCL to model the neutrino interaction as well as FSI and de-excitation. On the other hand, by placing the NuWro vertex into the INCL nucleus, by construction the vertex is the same in both models, making this a cleaner study on the impact of FSI. 
        
        To better understand how the vertex placement within the INCL nucleus affects our results, we study variations by also considering a swap based on radial position $|\vec{r}|$, or with a random nucleon. In Section \ref{sect:nue} we compare our results to these protocols to ensure the swapping procedure does not introduce bias in our final results.
    
        \begin{figure*}[]
        \centering
        \begin{subfigure}{0.49\textwidth}
            \includegraphics[width=0.9\linewidth]{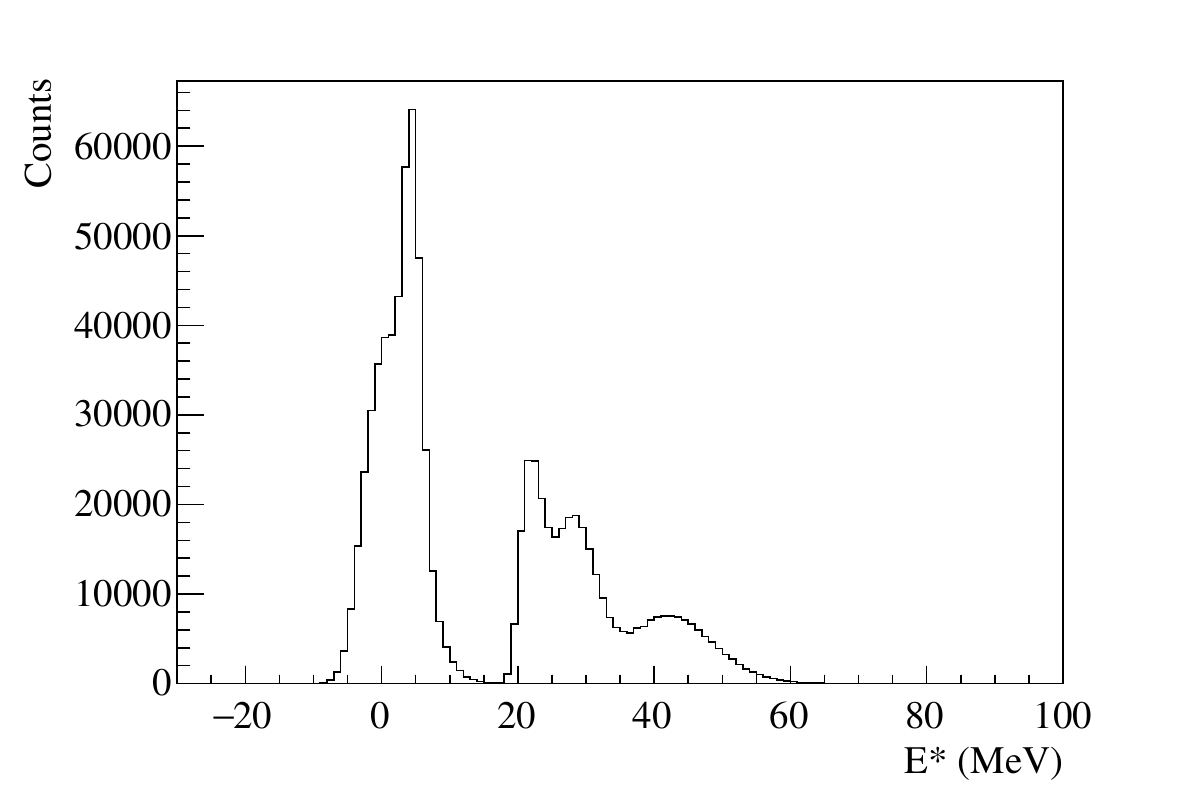} 
            \label{fig:remEstar-DUNE-noSRC}
        \end{subfigure}
        \begin{subfigure}{0.49\textwidth}
            \includegraphics[width=0.9\linewidth]{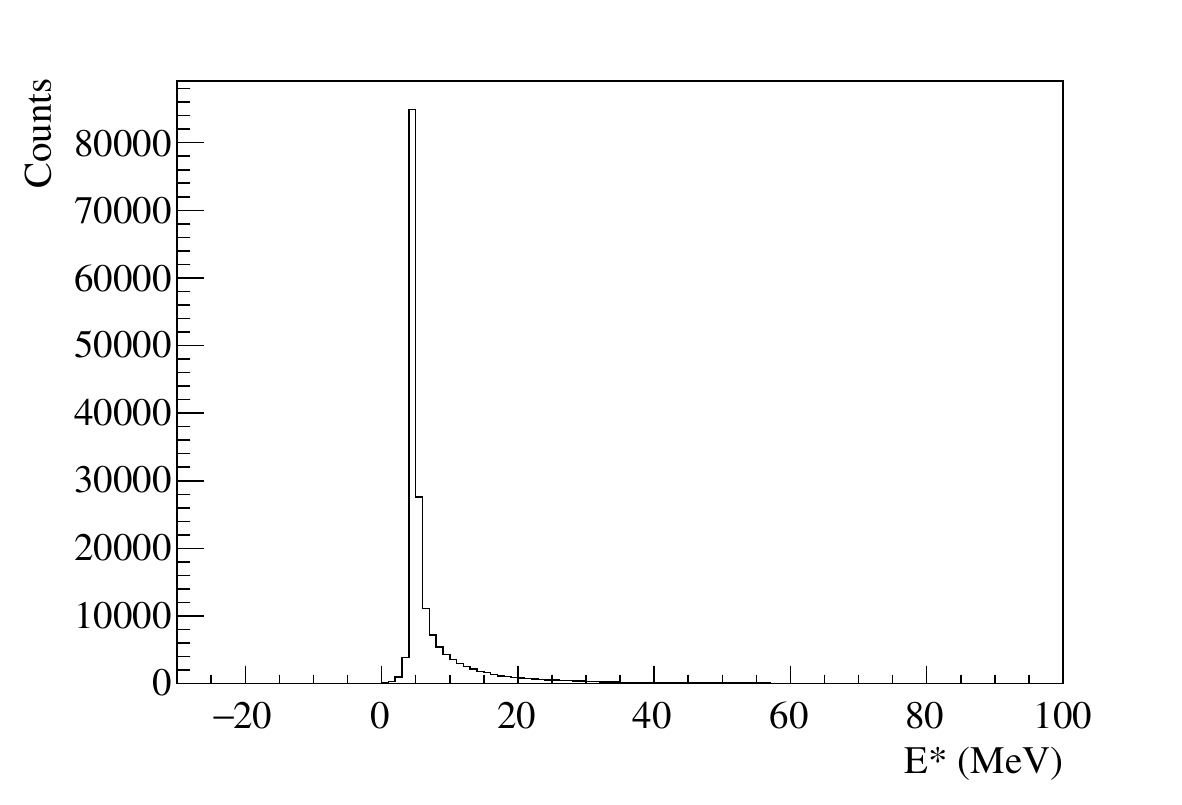}
            \label{fig:remEstar-DUNE-onlySRC}
        \end{subfigure}
        \caption{Excitation energy passed to the initial nuclear remnant when inserting the NuWro neutrino vertex into an INCL argon nucleus. For mean-field events with one struck neutron, we use the one-nucleon knock-out formula (left) and for correlated events on an SRC pair we use the two-nucleon knock-out formula (right).}
        \label{fig:remEstar}       
        \end{figure*}
    
        INCL+ABLA simulates nuclear de-excitation, so the energy of the nucleus after the neutrino interaction but before FSI must also be accounted for when inserting a neutrino vertex into the INCL cascade. Since NuWro has a ``space-like" cascade the energy of each individual nucleon is not known, and the nuclear potentials between NuWro and INCL do not match. In NuWro v25.11.1 energy conservation checks ensure that the missing energy $E_m > 0$, and do not enforce global energy conservation. On the other hand, the INCL ``time-like" cascade does track the entire nucleus and global energy conservation should be possible. In INCL the nucleus energy can be adjusted, after the neutrino interaction, via assigning an excitation energy $E^*$ to the initial nuclear remnant, i.e. the collection of non-struck nucleons. This does not assume the struck nucleon(s) leave the nucleus, but rather is a proxy for the energy transferred to the nuclear system by the neutrino interaction. To calculate this $E^*$ value we use global energy conservation at the point of the neutrino interaction in NuWro. The overall energy of the nuclear remnant $E_R$ must be
        \begin{equation}
            E_R = E_{\nu} + M_A - E_{l} - E_{p}^a \ (- E_{p}^b)
        \end{equation}
        where $E_\nu$ is the energy of the incident neutrino, $M_A$ is the rest mass of the target nucleus (which in this work is always $M(^{40}Ar)$), $E_{l}$ is the lepton energy and $E_{p}^a$ is the energy of the leading proton at the vertex. For the case of neutrino interactions with an SRC pair, $E_{p}^b$ is the energy of the second proton.
    
        Then through momentum conservation, we can write the missing momentum, $\vec{p}_m$, as
        \begin{equation}
            \vec{p}_m = \vec{p}_l + \vec{p}_{p}^{a} \ (+ \vec{p}_{p}^{b}) - \vec{p}_{\nu}
        \end{equation}
        where subscripts are the same as above, and the remnant momentum $\vec{p}_{R} = - \vec{p}_m$.
    
        The excitation energy of the interim remnant nucleus is the mass of the remnant after the interaction, minus the rest mass:
        \begin{equation}
            E^* = \sqrt{E_R^2 - |\vec{p_m}|^2} - M_{A-N}.
        \end{equation}
        If the interaction is from the mean-field part of the SF with one struck neutron, $M_{A-N} = M_{A-1}$ which is $M(^{39}$Ar$)$ in our studies. If the interaction comes from the correlated part of the SF, with an SRC pair of nucleons at the vertex, $M_{A-N} = M_{A-2}$ which is $M(^{39}$Cl$)$ in our studies.
        We assign this $E^*$ value to the INCL nucleus before FSI, apart from the case $E^* < 0$ where instead we assign $E^* = 0$. The impact of this patching between models is explored in Section \ref{sect:nue} by comparing to the case where we set $E^* = 0$ for all events, and the case where we do not apply an energy correction to the INCL nucleus at all.

        Figure \ref{fig:remEstar} shows the excitation energy of the initial nuclear remnant calculated for $1 \times 10 ^ 6$ $\nu_{\mu}$ CCQE interactions in the DUNE near detector flux, separated into events without SRCs and events with SRCs. Distinct energy bands from the SF of Ref. \cite{jiang_determination_2022} are seen in the single nucleon knock-out case. For a struck SRC pair, the distribution has less structure and peaks at lower $E^*$ since it comes from the two-nucleon knock-out formula, but remains above zero.
        
        The distribution for events without SRCs extends to -8.6 MeV; this is as a consequence of the shift between $E_m$ and $E^*$: NuWro ensures $E_m > 0$, and we have 
        \begin{equation}
            E_m =\sqrt{E_R^2 - |\vec{p_m}|^2} \; \;+ m_p \ (+m_p) - M_A.
        \end{equation}
        Here the second proton mass is only added for the struck SRC pair. For CCQE interactions on an argon nucleus with one mean-field neutron, $E^* = E_m - M(Ar^{39}) - m_p + M(Ar^{40})$ which is a shift of exactly $E^* = E_m - 8.6$ MeV.

\section{\label{sect:results}Results}

    \subsection{New processes in $\nu_\mu$ CCQE interactions on argon}\label{sect:channels}
            
        \begin{figure*}
            \centering
            \begin{subfigure}{\textwidth}
               \def\arraystretch{1.2}
               \begin{tabular}{ |c|c| } 
                    \hline
                    Code & Final State\\
                    \hline
                    A & transparent (no FSI or de-excitation) \\ 
                    B & p + $\mu$ + n/p/$\pi$\\ 
                    C & p + $\mu$ (not transparent) \\
                    D & $\mu$ + X \\
                    E & $\mu$ only \\
                    F & p + $\mu$ + clusters + X \\
                    G & p + $\gamma$s \\
                    \hline
                \end{tabular}
                \caption{Channel categorisation for the following migration matrices.}
                \label{table:channels}
            \end{subfigure}
            \begin{subfigure}{\textwidth}
                \includegraphics[width=0.44\linewidth]{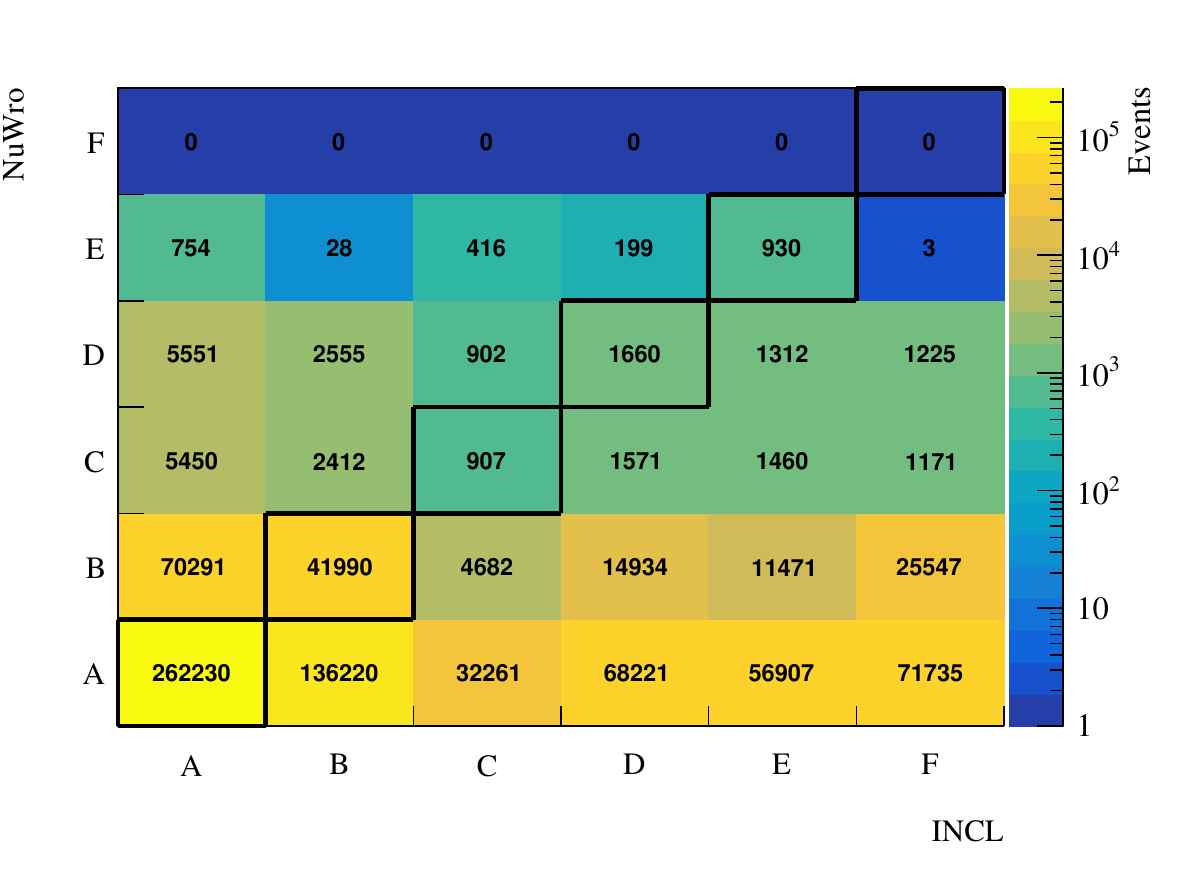}
                \includegraphics[width=0.46\linewidth]{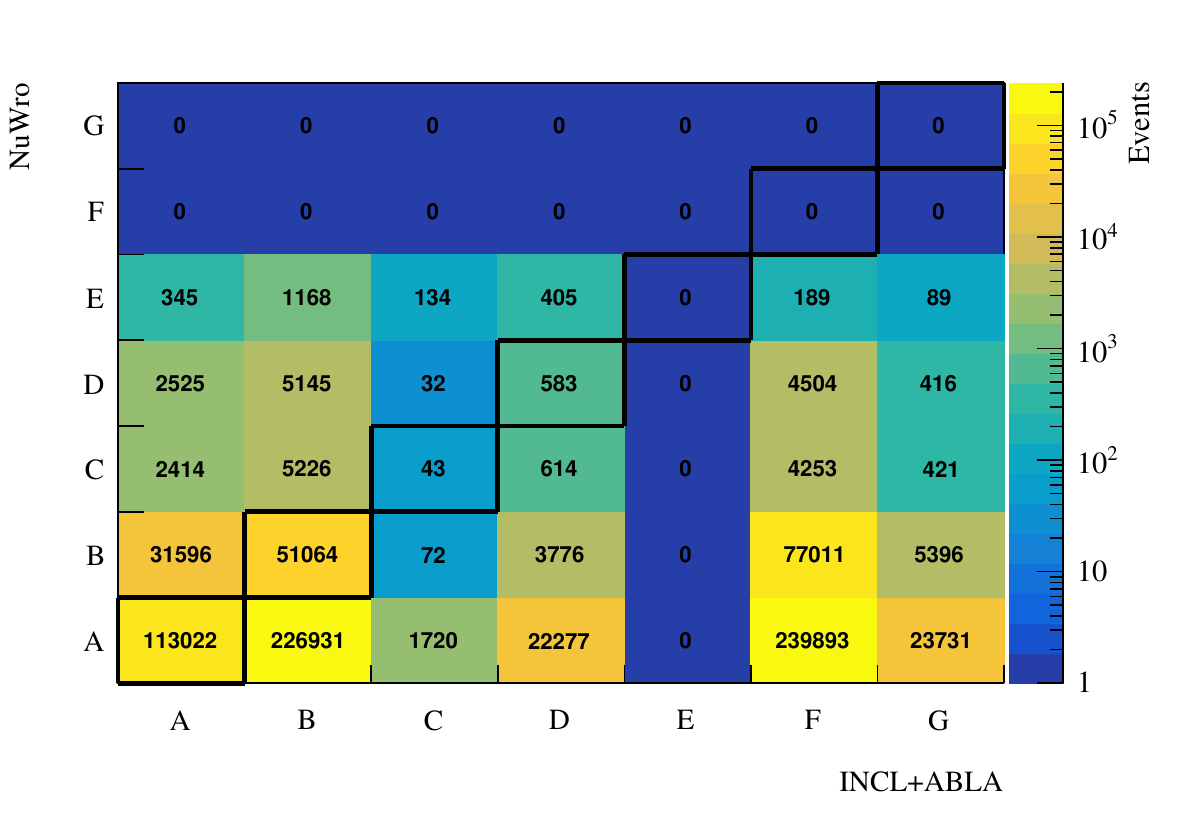}
                \caption{Events with one struck proton. Left: NuWro+INCL (cascade particles only), right: NuWro+INCL+ABLA (final state including de-excitation)}
                \label{fig:channel-mapping-noSRC}
            \end{subfigure}
            \begin{subfigure}{\textwidth}
                \includegraphics[width=0.44\linewidth]{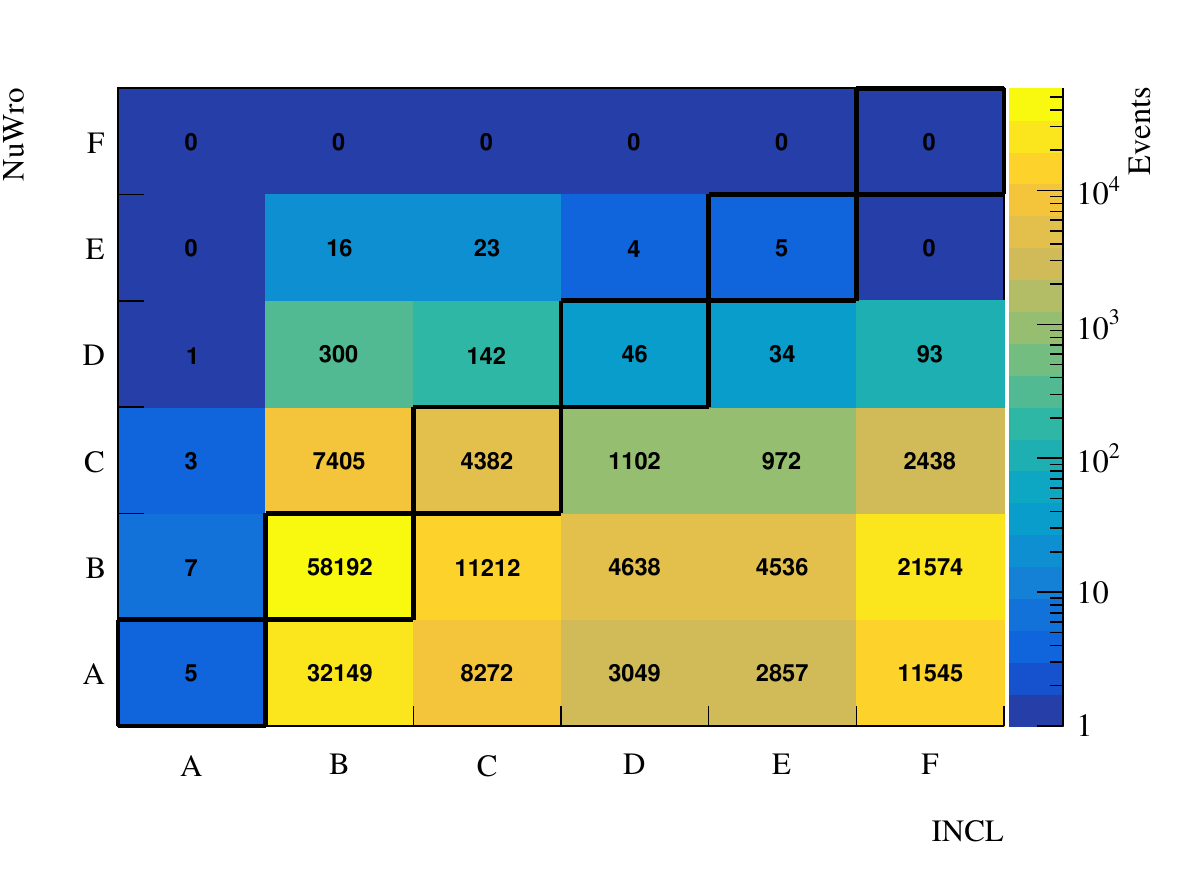}
                \includegraphics[width=0.46\linewidth]{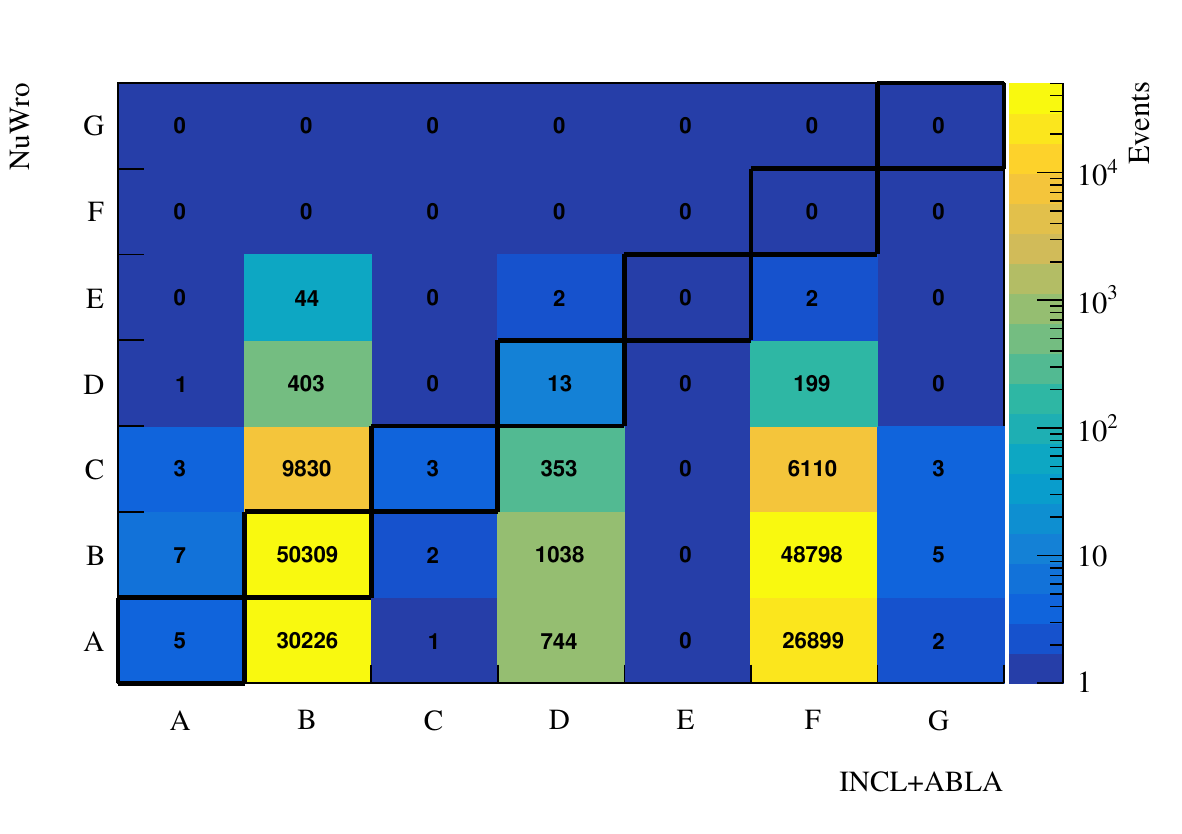} 
                \caption{Events with a struck SRC pair. Left: NuWro+INCL (cascade particles only), right: NuWro+INCL+ABLA (final state including de-excitation)}
                \label{fig:channel-mapping-onlySRC}
            \end{subfigure}
            \caption{Migration matrices when comparing NuWro FSI (y-axis) with INCL FSI (x-axis) (left) and INCL FSI with ABLA de-excitation (right) on an event-by-event basis. The diagonal is highlighted by a thicker border, to indicate where events would lie if the two FSI models were identical. Three events containing a proton, muon and only an eta meson or strange particles before de-excitation were excluded from the analysis.}   
            \label{fig:channel-mapping}
        \end{figure*}

        \begin{figure*}[]
            \centering
            \begin{subfigure}{0.49\textwidth}
                \includegraphics[width=0.9\linewidth]{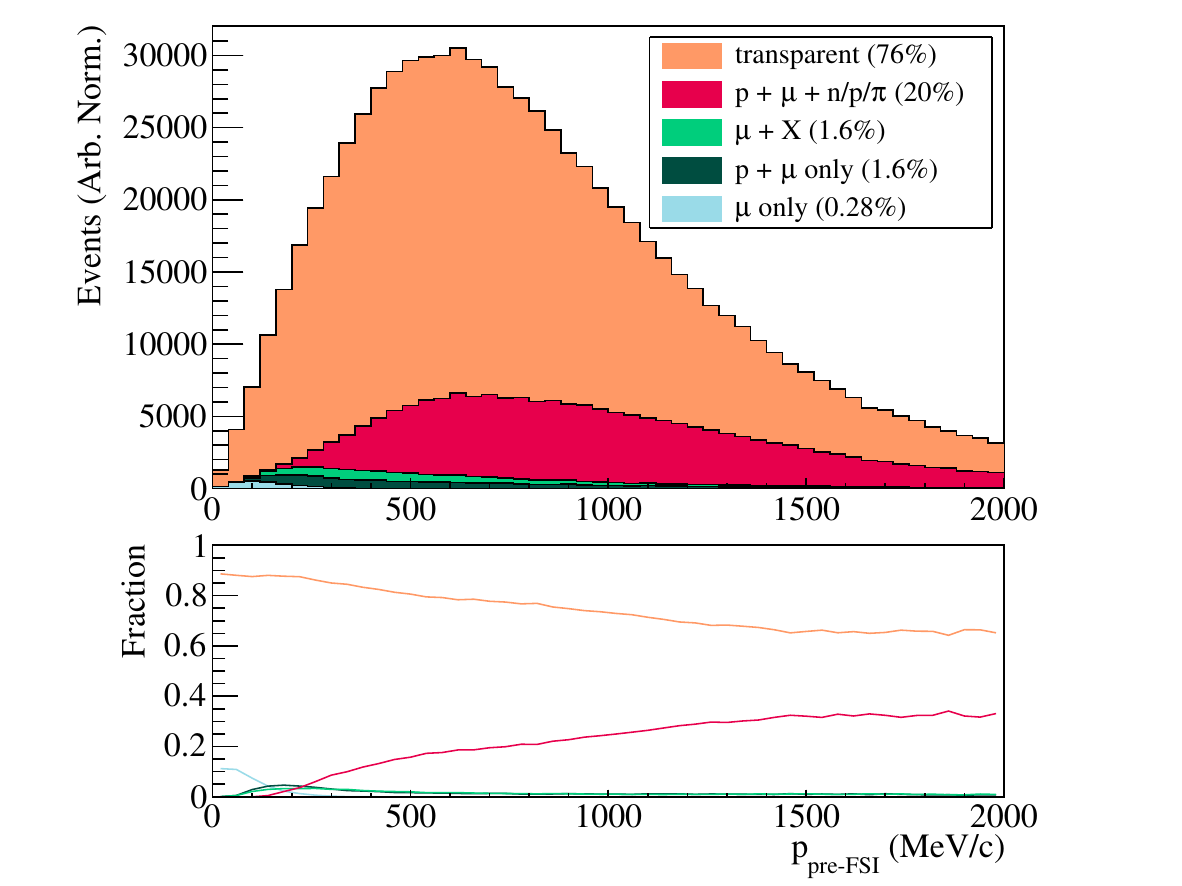}
                \caption{}
                \label{fig:NuWro-pi-noSRC}
            \end{subfigure}
            \begin{subfigure}{0.49\textwidth}
                \includegraphics[width=0.9\linewidth]{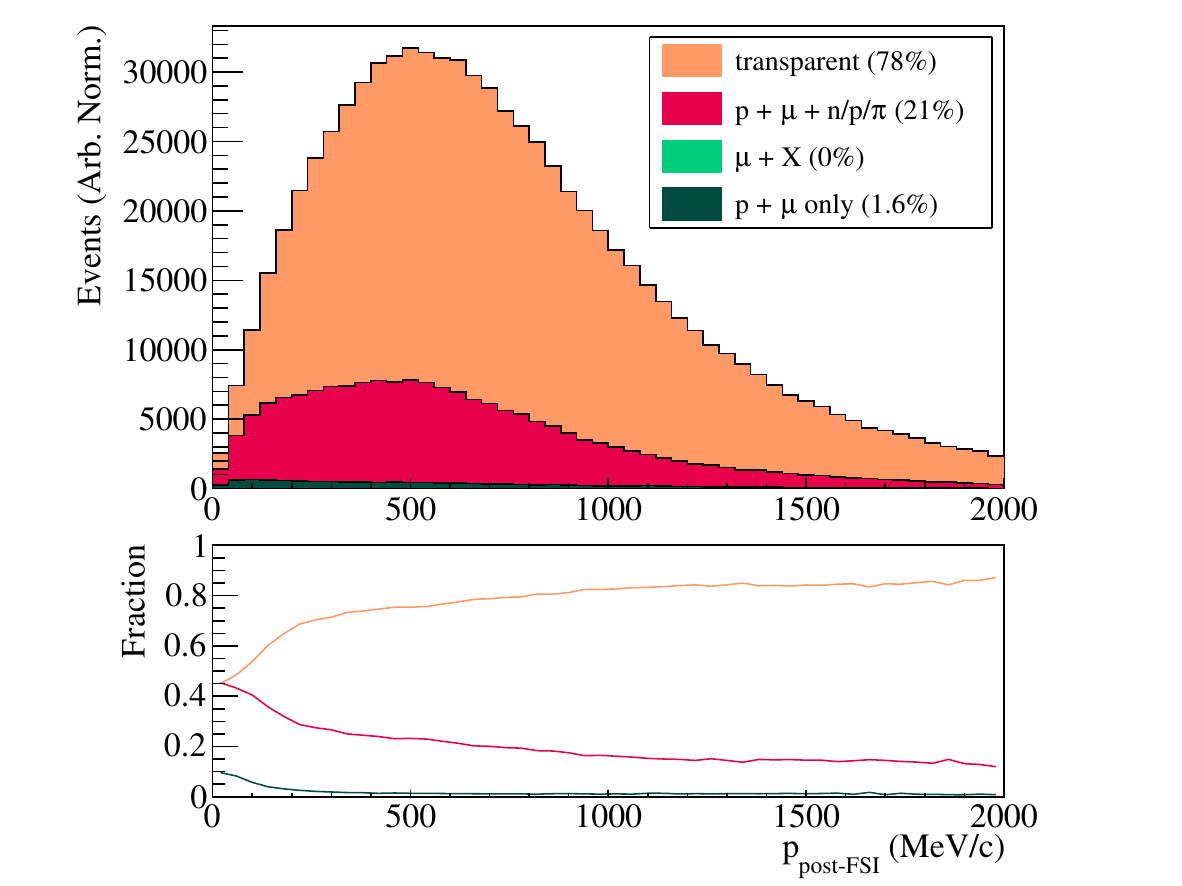}
                \caption{}
                \label{fig:NuWro-pf-noSRC}
            \end{subfigure}
            \begin{subfigure}{0.49\textwidth}
                \includegraphics[width=0.9\linewidth]{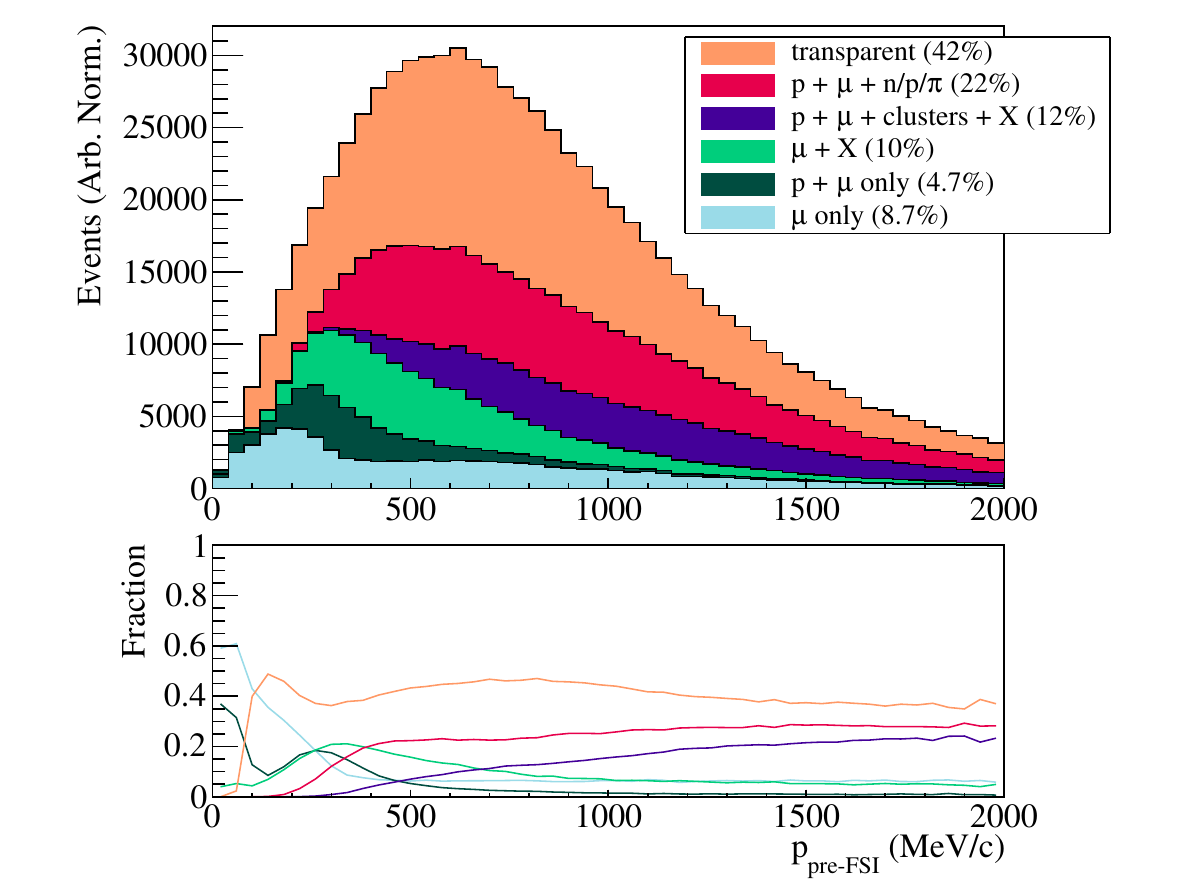}
                \caption{}
                \label{fig:INCL-pi-noSRC}
            \end{subfigure}
            \begin{subfigure}{0.49\textwidth}
                \includegraphics[width=0.9\linewidth]{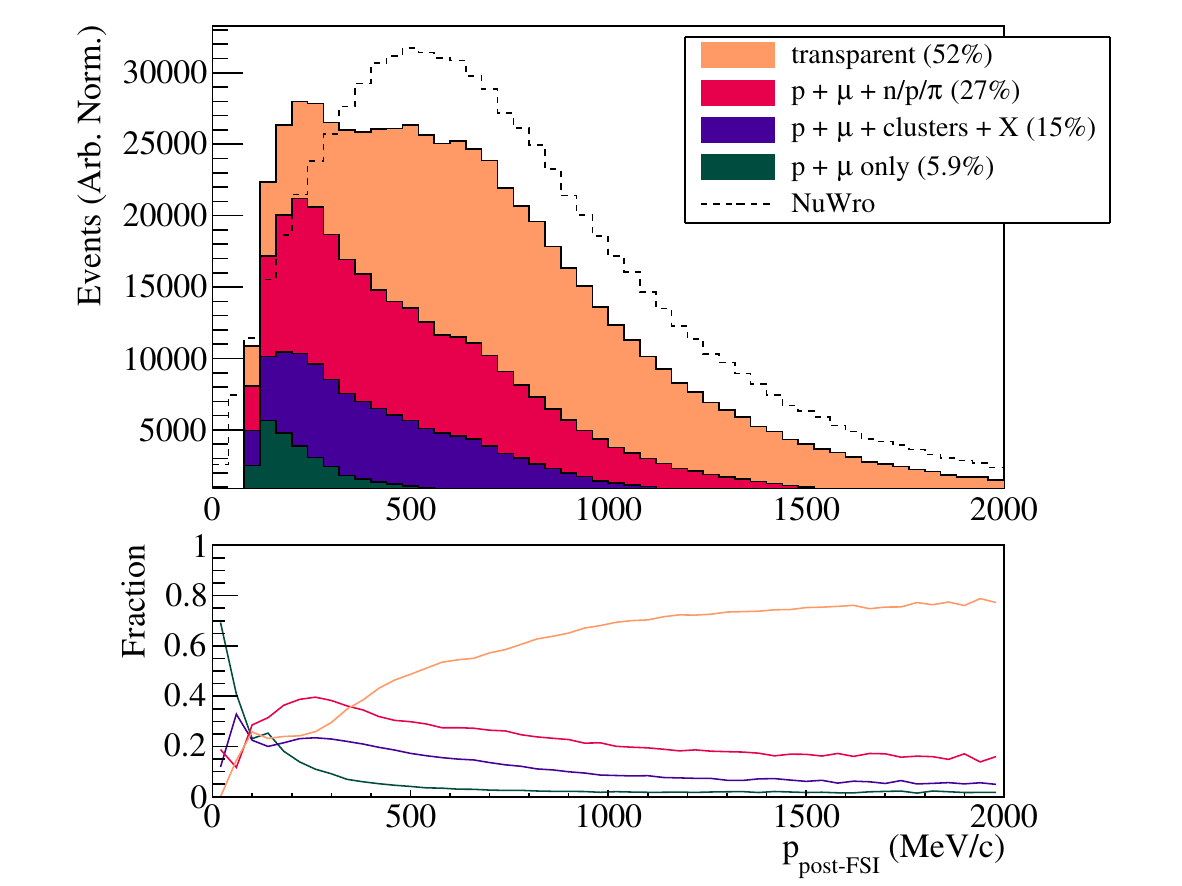}
                \caption{}
                \label{fig:INCL-pf-noSRC}
            \end{subfigure}
            \begin{subfigure}{0.49\textwidth}
                \includegraphics[width=0.9\linewidth]{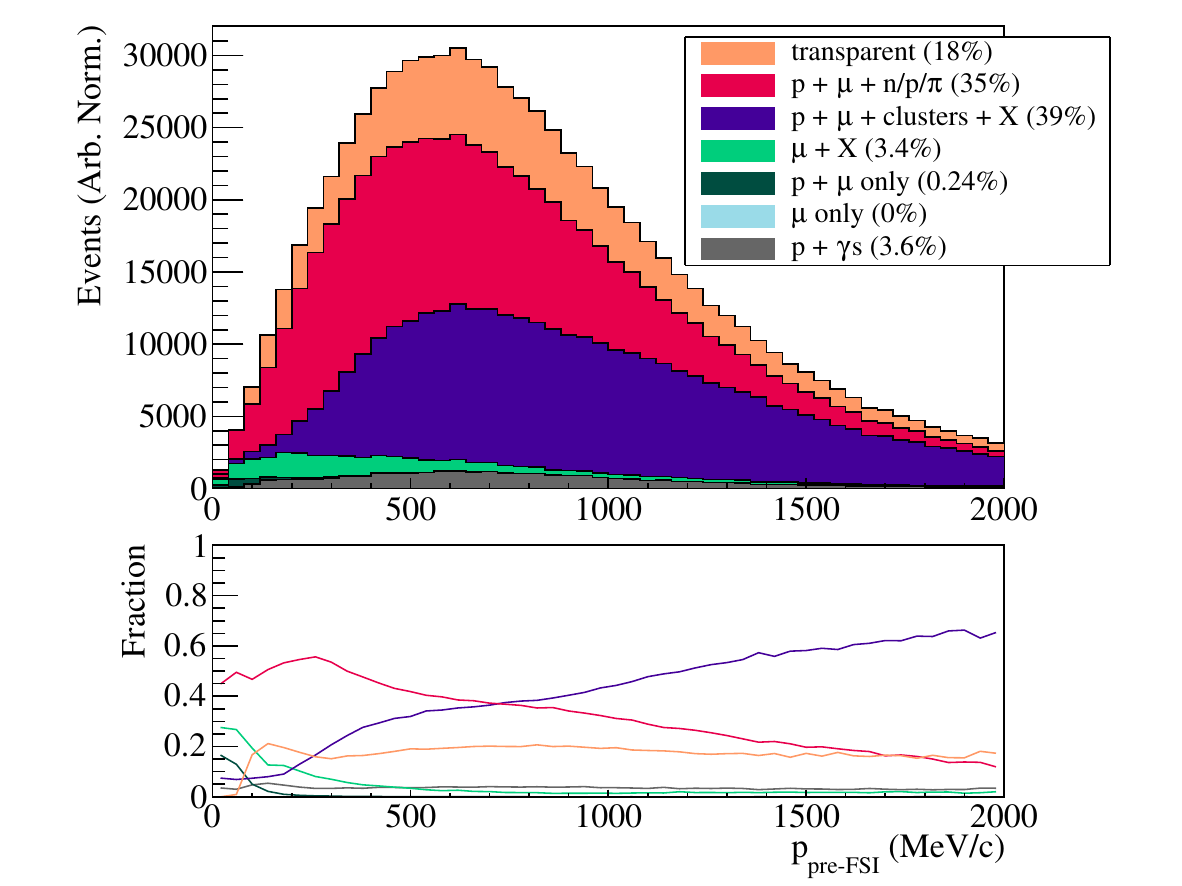}
                \caption{}
                \label{fig:INCL-pi-deex-noSRC}
            \end{subfigure}
            \begin{subfigure}{0.49\textwidth}
                \includegraphics[width=0.9\linewidth]{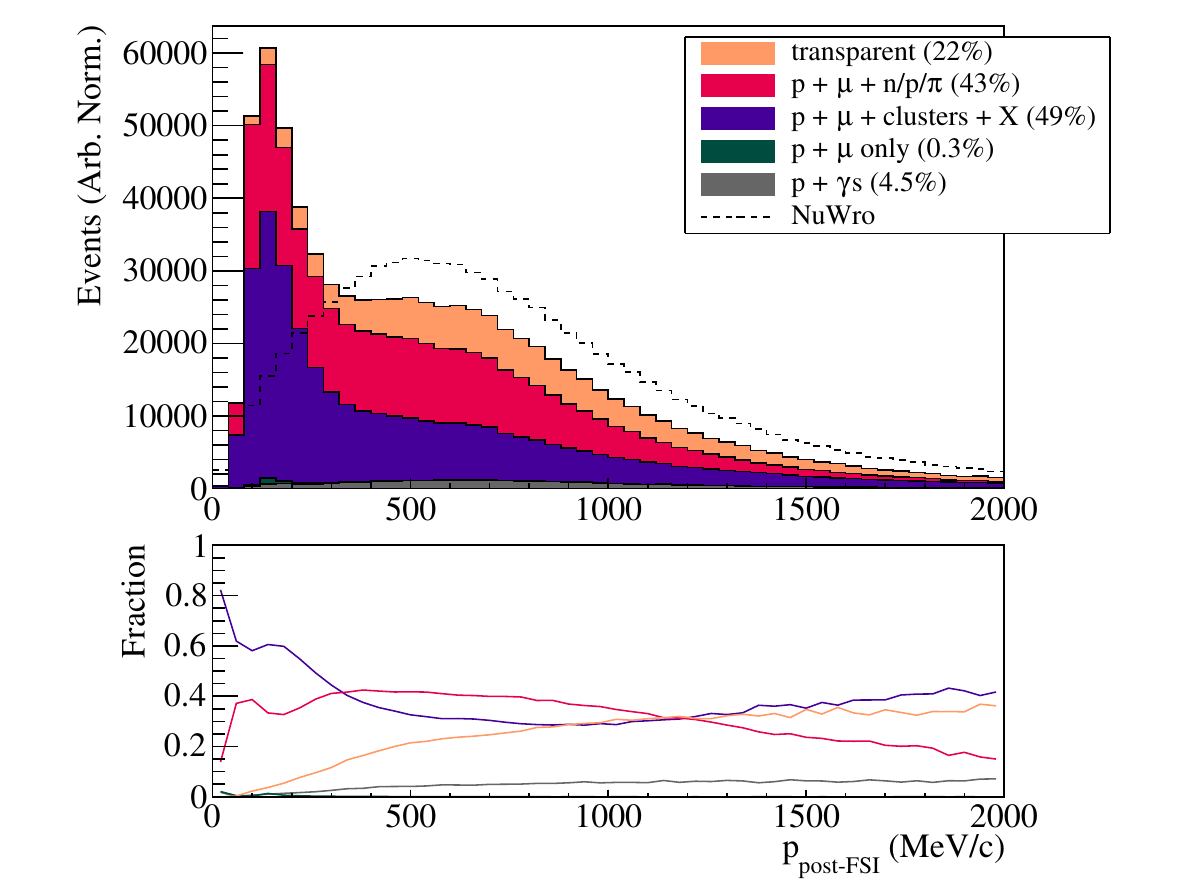}
                \caption{}
                \label{fig:INCL-pf-deex-noSRC}
            \end{subfigure}
        \caption{Momentum of the leading proton before FSI (left) and after FSI (right) for NuWro FSI (top row), after the INCL cascade (middle row), and after the INCL cascade followed by ABLA de-excitation (bottom row), for $\nu_\mu$ interactions with one struck neutron. The momentum distribution of the NuWro leading proton after FSI is overlaid onto the INCL and INCL+ABLA distributions to allow shape comparison.}
        \label{fig:proton-channels-noSRC}            
        \end{figure*}

        \begin{figure*}[]
            \centering
            \begin{subfigure}{0.49\textwidth}
                \includegraphics[width=0.9\linewidth]{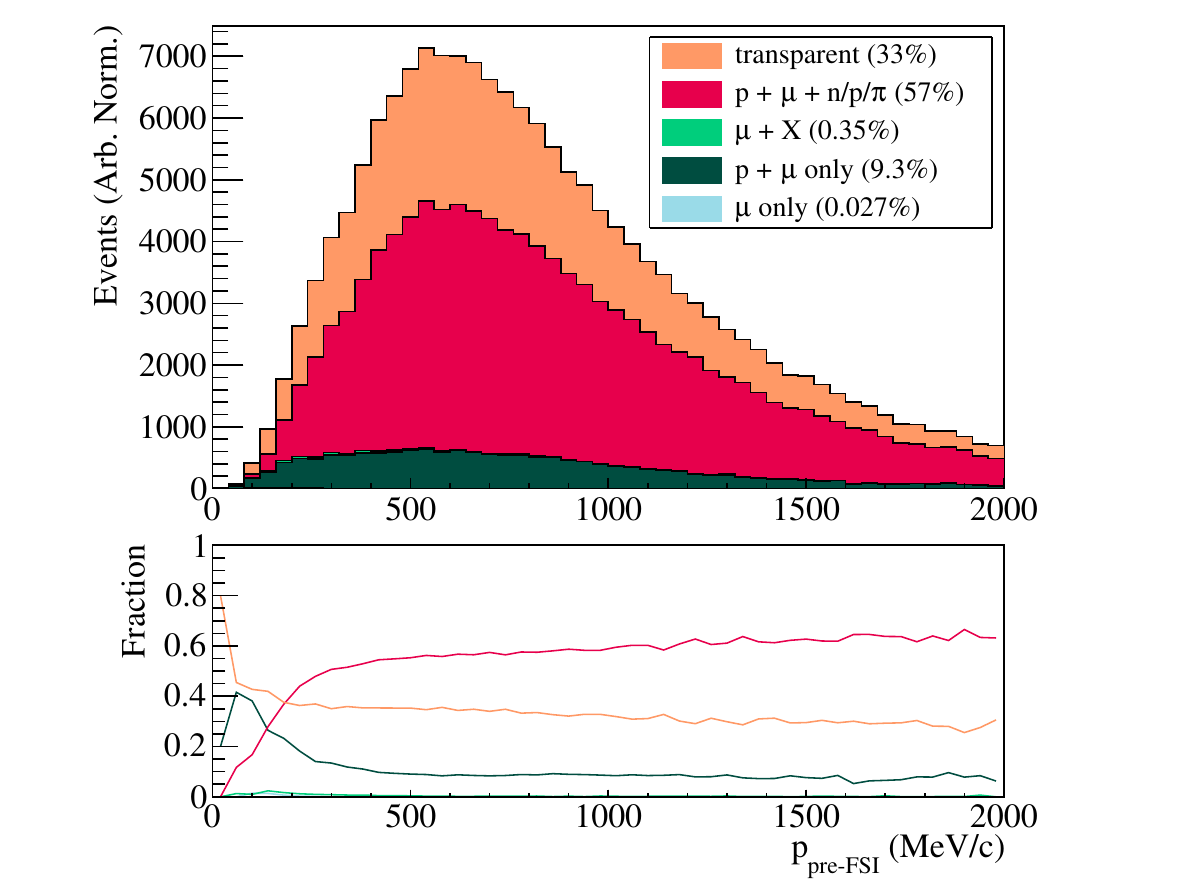} 
                \caption{}
                \label{fig:NuWro-pi-onlySRC}
            \end{subfigure}
            \begin{subfigure}{0.49\textwidth}
                \includegraphics[width=0.9\linewidth]{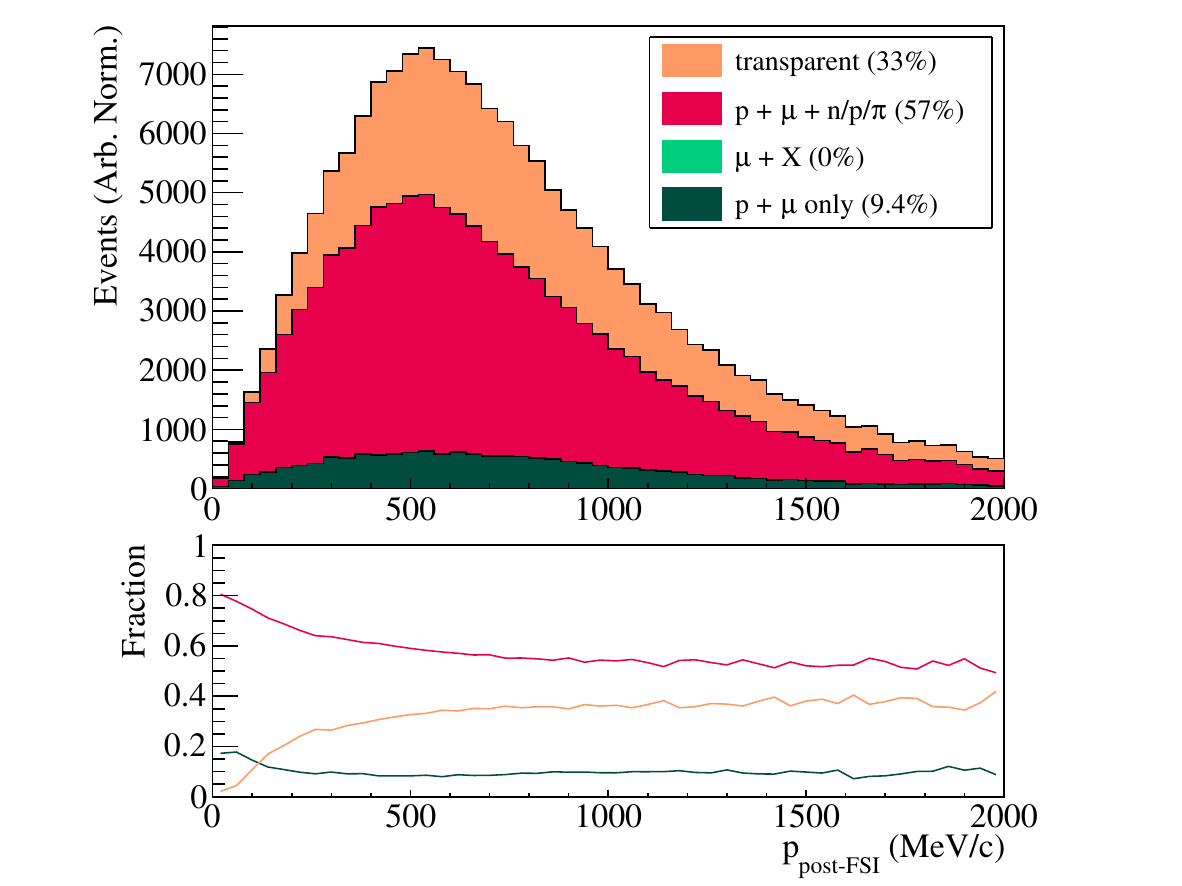} 
                \caption{}
                \label{fig:NuWro-pf-onlySRC}
            \end{subfigure}
            \begin{subfigure}{0.49\textwidth}
                \includegraphics[width=0.9\linewidth]{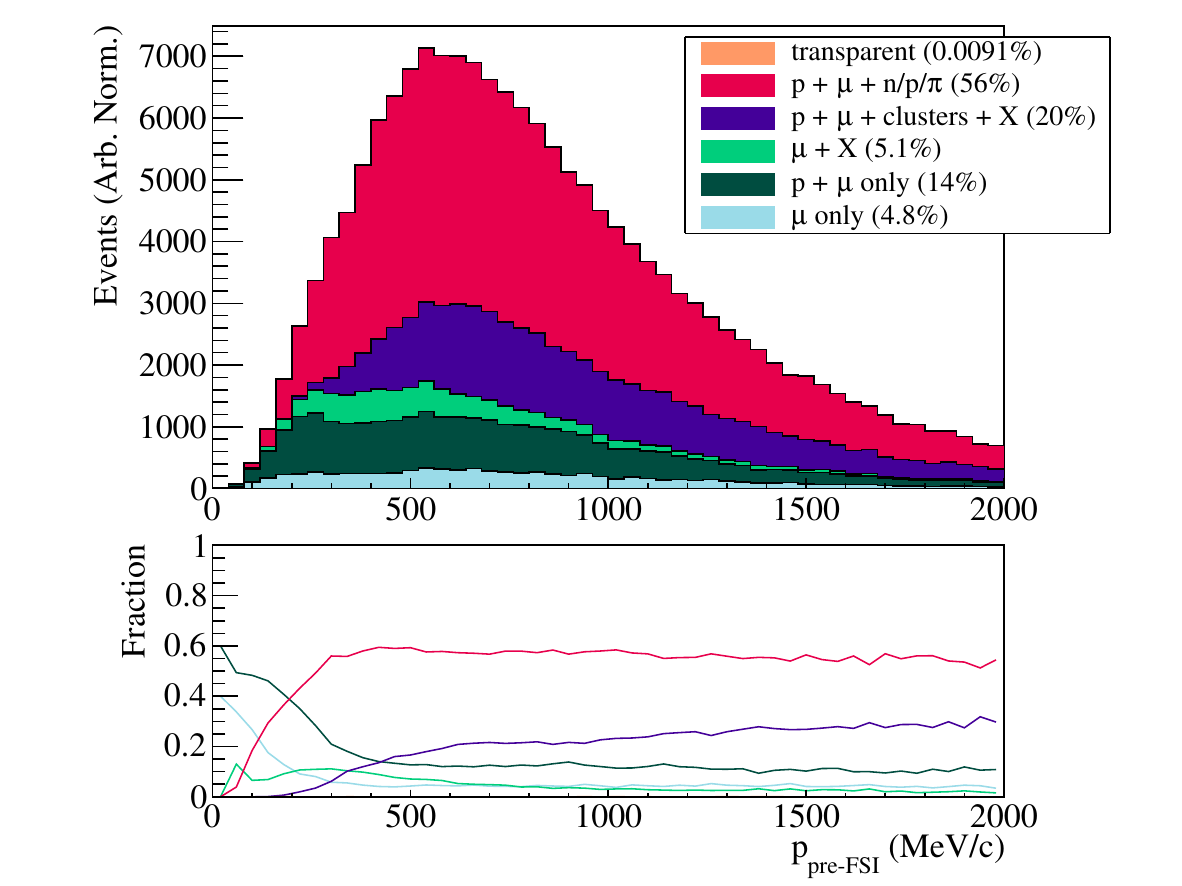}
                \caption{}
                \label{fig:INCL-pi-onlySRC}
            \end{subfigure}
            \begin{subfigure}{0.49\textwidth}
                \includegraphics[width=0.9\linewidth]{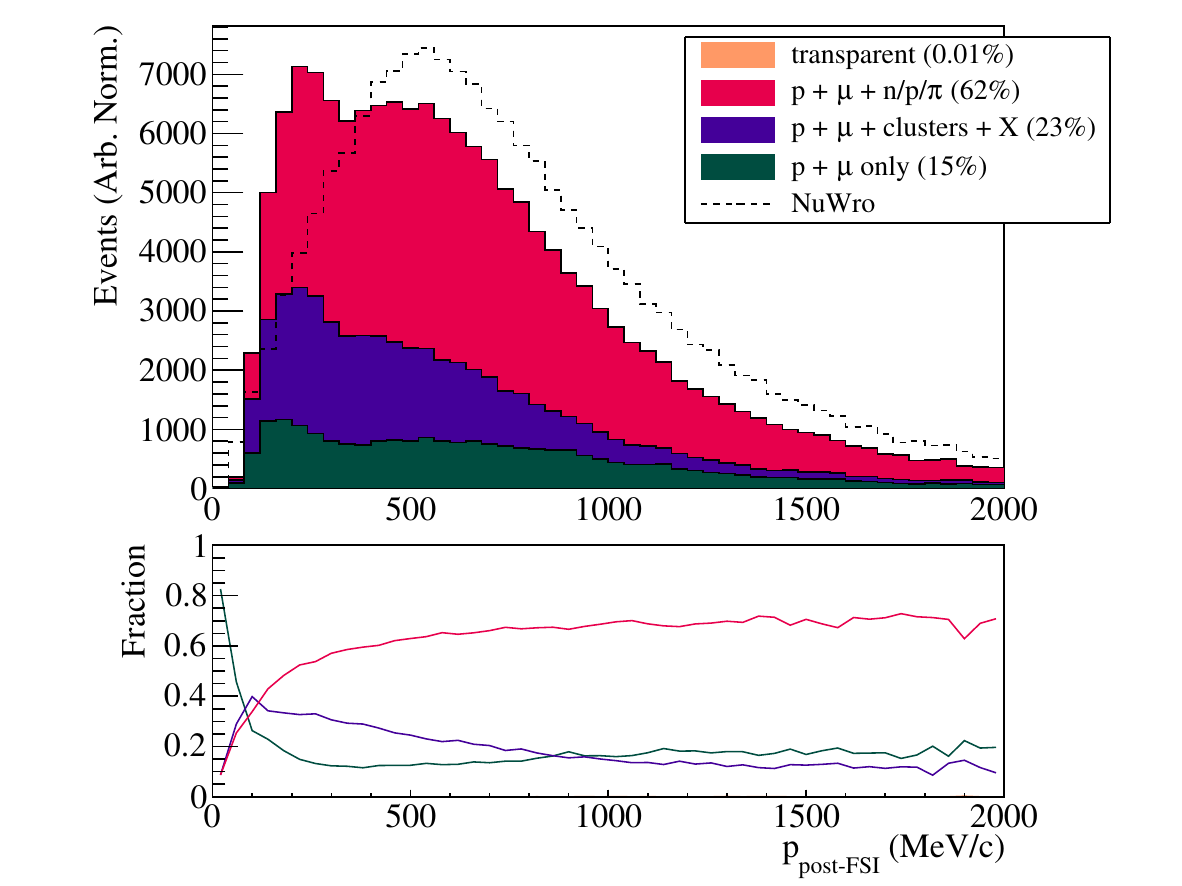}
                \caption{}
                \label{fig:INCL-pf-onlySRC}
            \end{subfigure}
            \begin{subfigure}{0.49\textwidth}
                \includegraphics[width=0.9\linewidth]{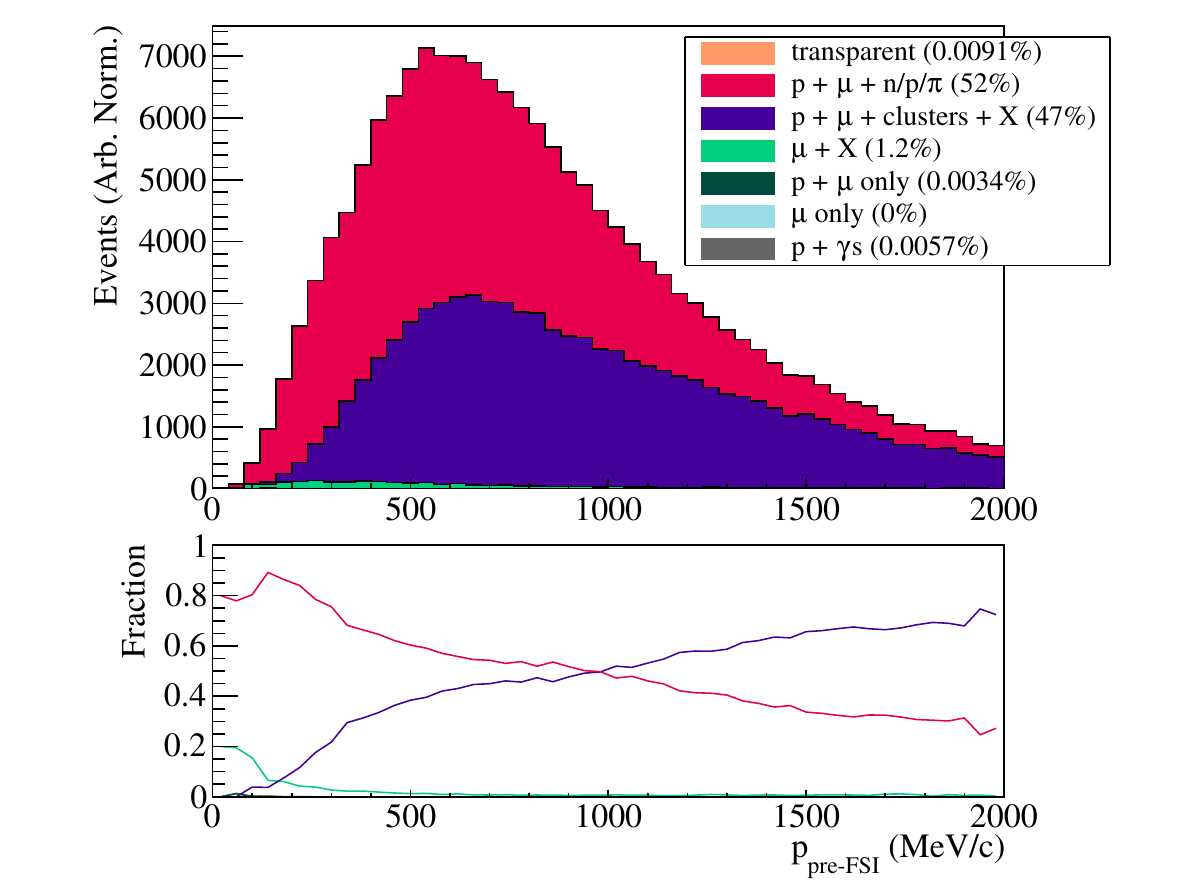}
                \caption{}
                \label{fig:INCL-pi-deex-onlySRC}
            \end{subfigure}
            \begin{subfigure}{0.49\textwidth}
                \includegraphics[width=0.9\linewidth]{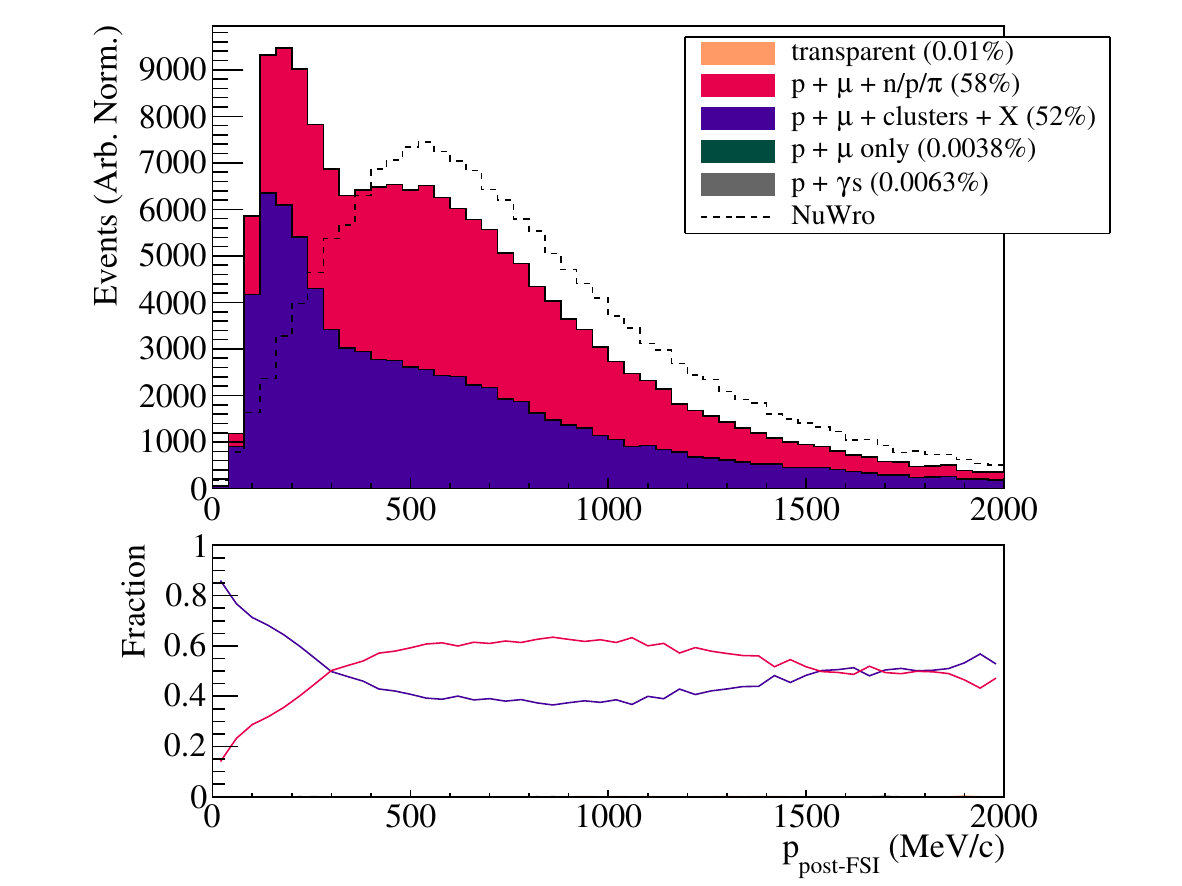}
                \caption{}
                \label{fig:INCL-pf-deex-onlySRC}
            \end{subfigure}
        \caption{Momentum of the leading proton before FSI (left) and after FSI (right) for NuWro FSI (top row), after the INCL cascade (middle row), and after the INCL cascade followed by ABLA de-excitation (bottom row), for $\nu_\mu$ interactions with an SRC pair. The momentum distribution of the NuWro leading proton after FSI is overlaid onto the INCL and INCL+ABLA distributions to allow shape comparison.}
        \label{fig:proton-channels-onlySRC}            
        \end{figure*}

        We compare the predictions of NuWro with NuWro+INCL+ABLA for events with a neutrino interaction with a single mean-field neutron, and separately for events with a neutrino interaction with an SRC pair of nucleons. In comparison to NuWro FSI, INCL+ABLA introduces both a new intranuclear cascade (INCL), and a de-excitation model (ABLA), so we show the separate impacts of these two steps by first showing the final-state after INCL only, and then the final-state after the full simulation INCL+ABLA. We categorise events into channels based on FSI effects, first showing the channel migration on an event-by-event basis in Figure \ref{fig:channel-mapping}, then analysing the contributions of each channel to distributions of the leading proton momentum before and after FSI in Figures \ref{fig:proton-channels-noSRC} and \ref{fig:proton-channels-onlySRC}.

        The channels are separated by the multiplicity and particle type in the final state, as shown in Table \ref{table:channels}. All final states contain the muon from the CCQE vertex, and in both models the muon is unchanged by FSI. X represents any number of particles that are not a proton. ``Transparent" indicates events where there is no FSI or nuclear remnant de-excitation, and the leading proton (or both SRC protons) emerges with $|\Delta \vec{p}| < 1$ MeV/c. ``p + $\mu$ + n/p/$\pi$" are events where at least one proton is emitted, alongside either additional nucleons or pions. ``p + $\mu$" indicates events where the final state contains only one muon and one proton, but the proton momentum is changed by FSI. ``$\mu$ + X" are events where vertex proton(s) are absorbed but other final state particles are produced. ``$\mu$ only" is events where the proton(s) from the vertex are absorbed and only the muon emerges. ``p + $\mu$ + clusters + X" is a unique final state to INCL, where at least one nuclear cluster is emitted during the intranuclear cascade alongside at least one proton. ``p + $\gamma$s" is unique to INCL+ABLA, where one proton is emitted alongside one or more de-excitation photons.
        
        In Figure \ref{fig:channel-mapping}, we analyse the migration event-by-event between channels depending on the FSI model. A single neutrino vertex generated by the NuWro CCQE model is run separately through both NuWro and INCL+ABLA FSI, and the final-state channels for NuWro, INCL and INCL+ABLA are compared. The two FSI models are very different. Figure \ref{fig:channel-mapping-noSRC} shows the one-nucleon knockout case, where in NuWro transparent events dominate, followed by multiple nucleon production, with very few events involving proton absorption, or single nucleon knockout that is not transparent. After the INCL cascade, transparent events are also dominant, but far more events are not transparent. There are many more events with multiple nucleon emission, and 12\% of neutrino interactions on a mean-field neutron contain nuclear cluster emission from the cascade, a significant proportion for a process that is not modelled in the default FSI of neutrino generators. After de-excitation, nuclear cluster emission is the most dominant channel. All absorption events are followed by de-excitation, so no ``$\mu$ only" events remain, and one-proton final states are mostly replaced by final states with higher particle multiplicity.

        In the case of struck SRC pairs, Figure \ref{fig:channel-mapping-onlySRC}, the picture is very different. In NuWro, multiple nucleon production and events without FSI are most common. In contrast, almost all events that are transparent after NuWro FSI fall into the categories ``p + $\mu$ + n/p/$\pi$" or ``p + $\mu$ + clusters + X" after INCL FSI, so the likelihood of both protons emerging from the INCL nucleus without undergoing any FSI collisions is much lower. After de-excitation with ABLA, these two channels still dominate, with final states involving only one proton or no protons extremely unlikely. 

        We can analyse the distribution of the momentum of the leading proton before and after FSI for different channels. Ref. \cite{ershova_role_2023} showed that using INCL+ABLA for FSI compared to NuWro for carbon nuclei can introduce overall shape differences as well as changing the dominant FSI channels in different regions of phase space. We see the same trend here for argon nuclei, and the difference between models is even more pronounced. 
        
        For interactions with only one struck neutron, the left column of Figure \ref{fig:proton-channels-noSRC} shows the momentum of the leading proton before FSI. The overall shape is identical by construction, but the relative contributions of the channels are very different. Hadron production increases with the momentum of the vertex proton; notably in INCL, cascade production of nuclear clusters also rises. The rise is sharper when also accounting for nuclear clusters from de-excitation. Proton absorption channels also retain more significance in INCL compared to NuWro; the model doesn't simply predict production of more final-state particles, rather more FSI collisions which can also increase absorption processes.
    
        The right column of Figure \ref{fig:proton-channels-noSRC} shows the momentum of the leading proton after FSI. There is a very significant shape difference between NuWro and INCL. In the NuWro FSI model, the majority of events are transparent. Events with multiple nucleons are pushed to lower leading proton momentum; this energy is distributed during FSI into collisions or other particles. INCL has the same trend but much more pronounced, with nuclear cluster production and re-interactions also reducing the momentum of the leading proton, so that transparent events make up the majority of events at higher leading proton momentum. INCL+ABLA has a significant peak at low leading proton momentum, caused by proton absorption during the cascade, followed by emission of a low-momentum proton during de-excitation.

        For neutrino interactions with an SRC pair, the left column of Figure \ref{fig:proton-channels-onlySRC} show the momentum of the leading proton before FSI. For both models, multiple nucleon production dominates, although with INCL nuclear cluster production increases with the leading proton momentum. Events with the absorption of one of the protons are less likely, and present mostly where the leading proton has low initial momentum. The right column shows the momentum of the leading proton after FSI. Since there are two protons before FSI, the distribution does not shift as much to lower momentum after FSI as the likelihood of one of the protons retaining more momentum through the nucleus is higher. However, there is still a significant peak from protons from de-excitation from INCL+ABLA.

    \subsection{Intranuclear cascade and de-excitation contributions to nuclear cluster emission}\label{sect:spectra}

        \begin{table}
            \caption{The production mechanism and quantity of each hadron produced in $1 \times 10 ^ 6$ $\nu_{\mu}$ CCQE interactions in the DUNE near detector flux, comparing NuWro FSI and INCL+ABLA FSI. NuWro FSI can only produce final-state particles in the cascade, whereas INCL+ABLA can be split into those produced in the INCL intranuclear cascade and those produced by ABLA during de-excitation. NuWro does not simulate production of nuclear clusters by any mechanism.}
            \label{table:pDists}
            \begin{center}
                \def\arraystretch{1.2}
                \begin{tabular}{ |c|c|c|c|c| } 
                    \hline
                    \multirow{3}{4em}{\parbox{1\linewidth}{Particle\vspace{1em}}} & \multirow{3}{6em}{\parbox{1\linewidth}{NuWro total\vspace{1em}}} & INCL & ABLA & INCL+ABLA \\
                    & & (cascade) & (de-excitation) & total \\
                    \hline
                    p & 1,293,018 & 1,137,751 & 659,990 & 1,797,741 \\ 
                    n & 344,386 & 475,830 & 1,512,416 & 1,988,246 \\ 
                    D & 0 & 159,276 & 215,352 & 374,628 \\
                    T & 0 & 20,565 & 105,331 & 125,896 \\
                    $^3$He & 0 & 19,076 & 73,631 & 92,707 \\
                    $\alpha$ & 0 & 35,756 & 552,968 & 588,724\\
                    \hline
                    
                    \hline
                \end{tabular}
            \end{center}
        \end{table}

        A novel feature of the INCL+ABLA FSI model is the production of nuclear clusters, both from the cascade and de-excitation. We focus on the four lightest nuclear clusters, which are the only ones emitted in significant quantities in our simulations. These are deuterons, tritons, $^3$He nuclei and $\alpha$ particles. We also include protons and neutrons for reference, since these can be compared between the NuWro FSI model and the INCL+ABLA FSI model. Table \ref{table:pDists} shows the total rates of production of each nucleon and nuclear cluster, where for INCL+ABLA we also separately show particles emitted during the cascade and during de-excitation. With the exception of cascade protons, INCL emits more of each particle species. A significant proportion of particles emitted by INCL+ABLA are from de-excitation, which tend to be much lower in energy than those from the cascade.
        
\begin{figure*}[]
            \centering
            \begin{subfigure}{0.49\textwidth}
                \centering
                \includegraphics[width=0.9\linewidth]{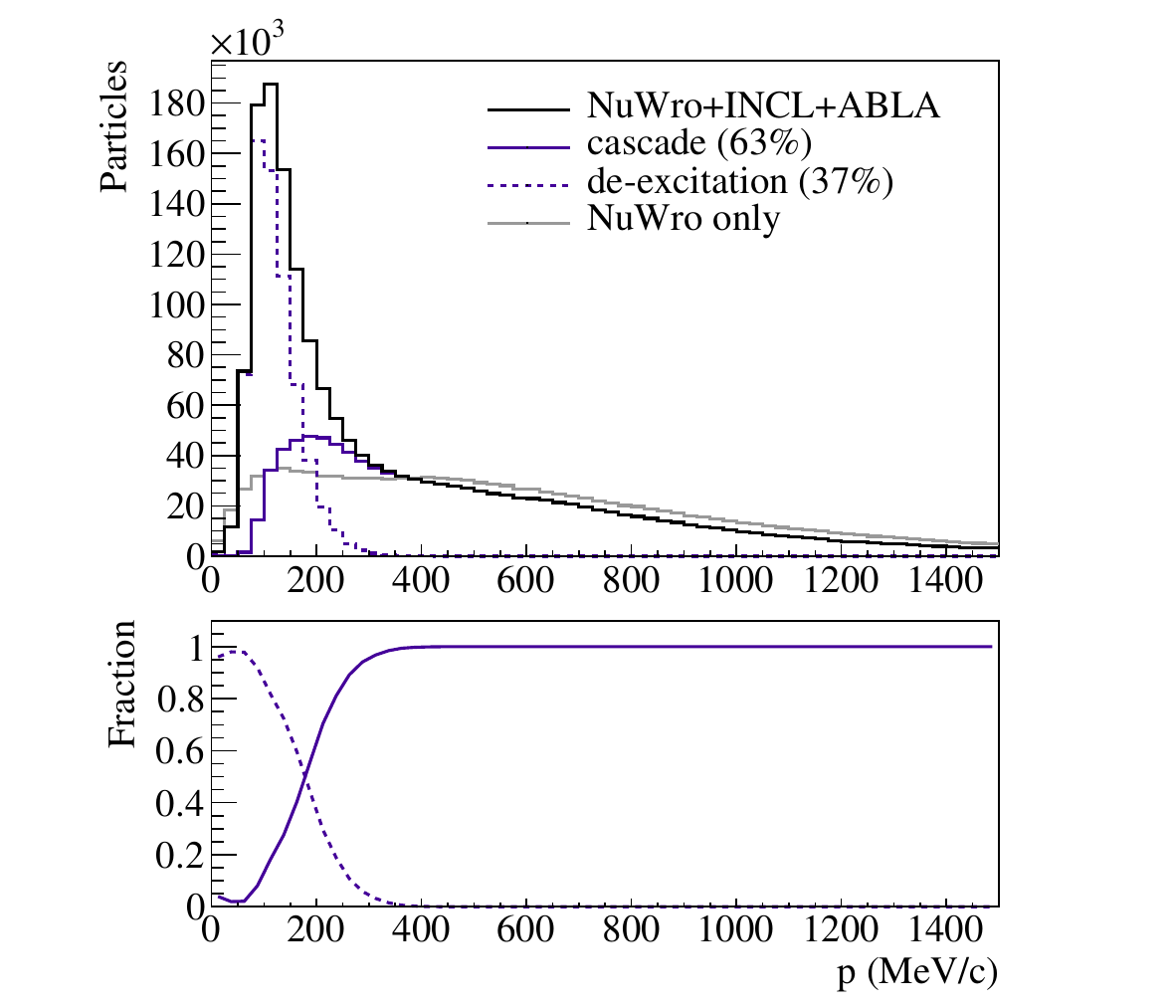}
                \caption{protons}
                \label{fig:p-deex-cascade}
            \end{subfigure}
            \begin{subfigure}{0.49\textwidth}
                \centering
                \includegraphics[width=0.9\linewidth]{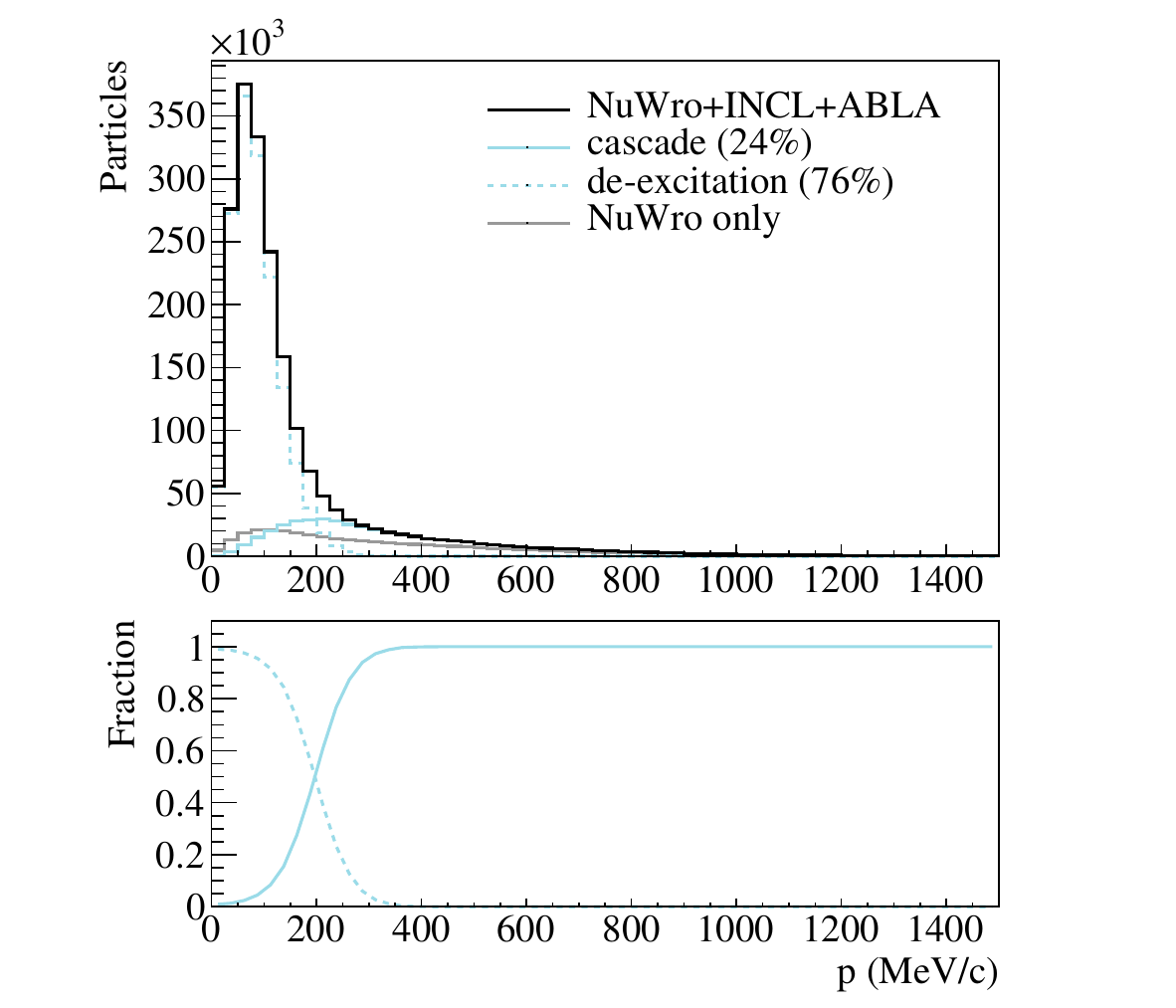}
                \caption{neutrons}
                \label{fig:n-deex-cascade}
            \end{subfigure}
            \caption{Momentum distribution of protons (left) and neutrons (right). For INCL+ABLA FSI, the overall distribution is shown in black and the components from the cascade and de-excitation are shown separately in colour, with a dashed line for de-excitation. NuWro FSI does not have a de-excitation component, so the entire NuWro distribution is shown by the grey line. The fractional contributions of the intranuclear cascade and de-excitation mechanisms are also shown for INCL+ABLA FSI, with their overall percentage shown in the legend.}
            \label{fig:nucleons-deex-cascade}
        \end{figure*}

        To quantify this, Figure \ref{fig:nucleons-deex-cascade} shows the momentum distributions of neutrons and protons, separating nucleons emitted in FSI using the INCL+ABLA model into those from de-excitation and the cascade, with the NuWro model shown for comparison. As discussed above, protons from the cascade are pushed to lower momentum due to more FSI collisions in INCL than NuWro. There is also a large increase in low momentum protons due to the introduction of de-excitation processes. For neutrons, the cascade neutron distribution is lower in rate in NuWro than INCL, since neutrons are only emitted during FSI or de-excitation in CCQE interactions, and INCL has stronger FSI effects. Neutrons also have a large de-excitation peak at low momentum from ABLA which is not simulated in NuWro.

\begin{figure*}[]
            \centering
            \begin{subfigure}{0.49\textwidth}
                \centering
                \includegraphics[width=0.9\linewidth]{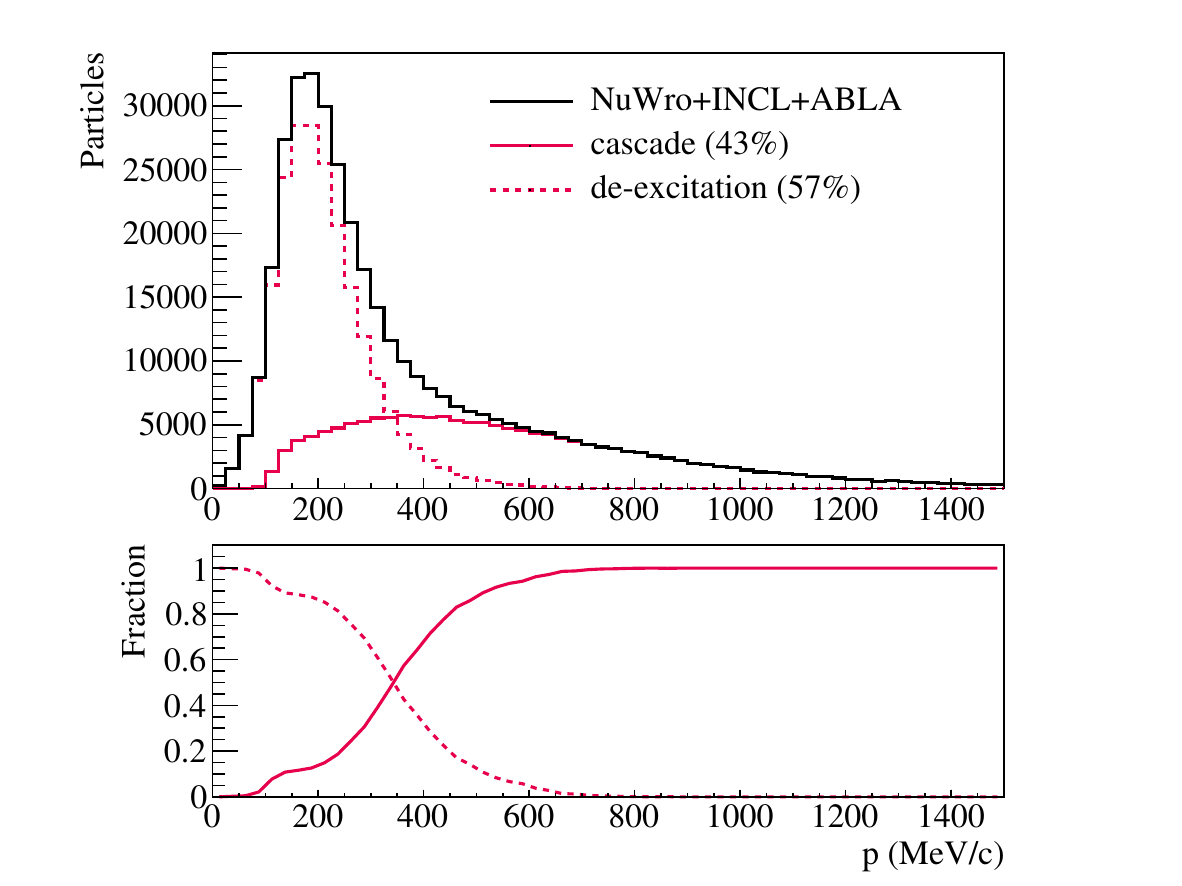} 
                \caption{deuterons}
                \label{fig:d-deex-cascade}
            \end{subfigure}
            \begin{subfigure}{0.49\textwidth}
                \centering
                \includegraphics[width=0.9\linewidth]{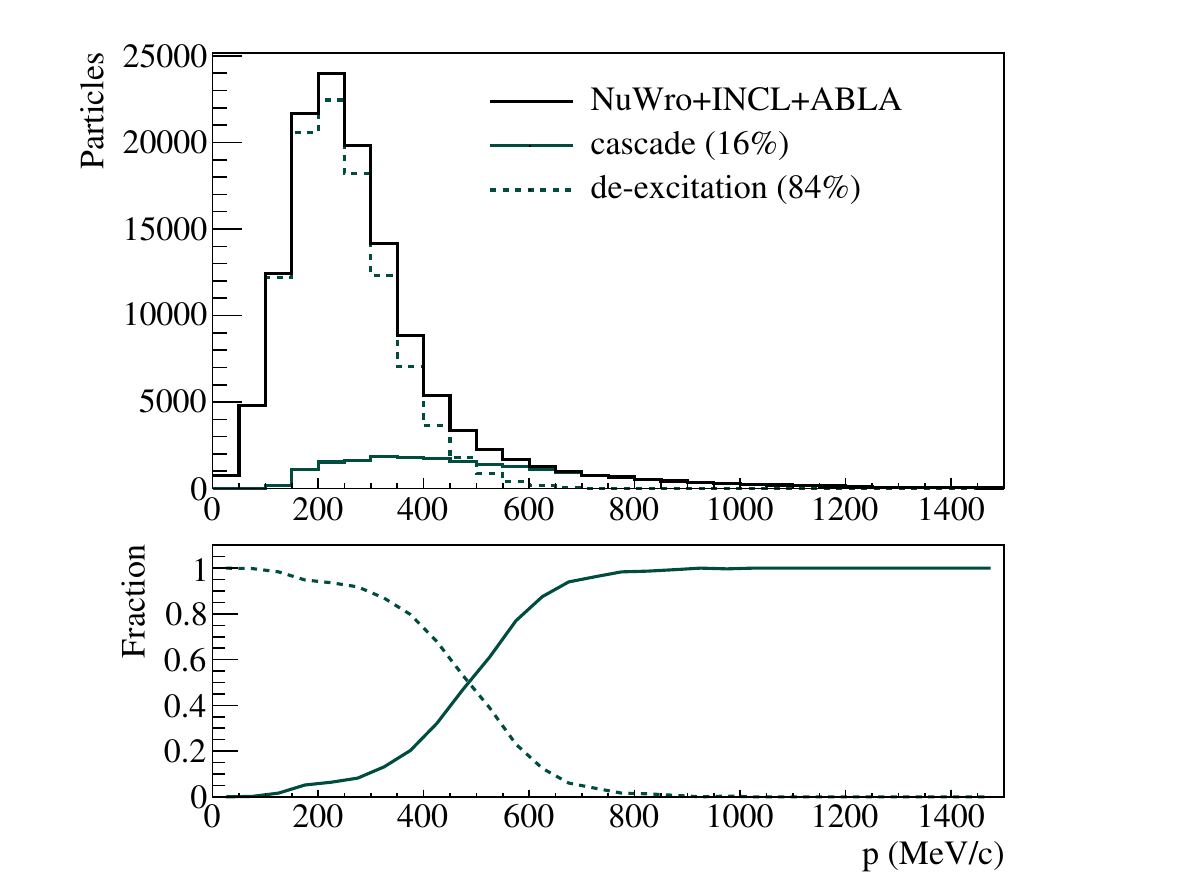} 
                \caption{tritons}
                \label{fig:t-deex-cascade}
            \end{subfigure}
            \begin{subfigure}{0.49\textwidth}
                \centering
                \includegraphics[width=0.9\linewidth]{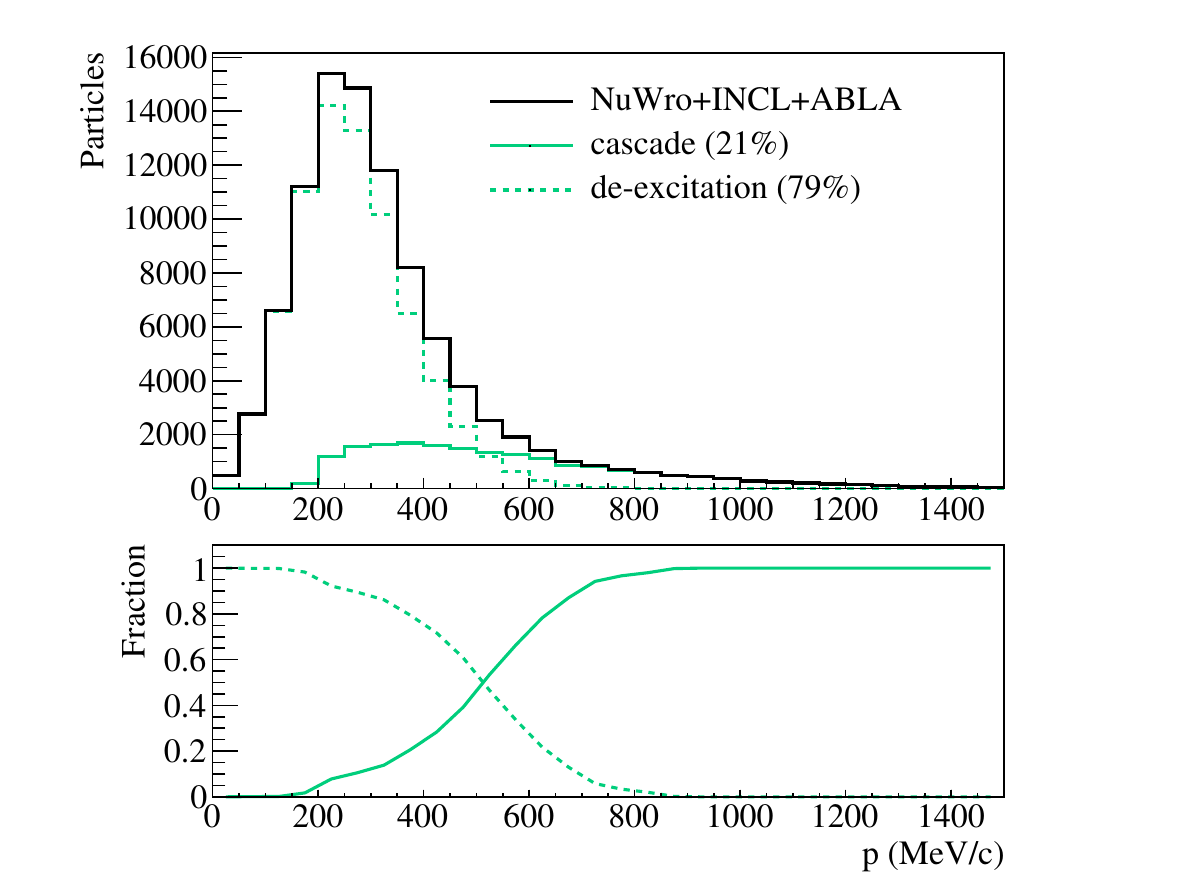} 
                \caption{$^3$He nuclei}
                \label{fig:he3-deex-cascade}
            \end{subfigure}
            \begin{subfigure}{0.49\textwidth}
                \centering
                \includegraphics[width=0.9\linewidth]{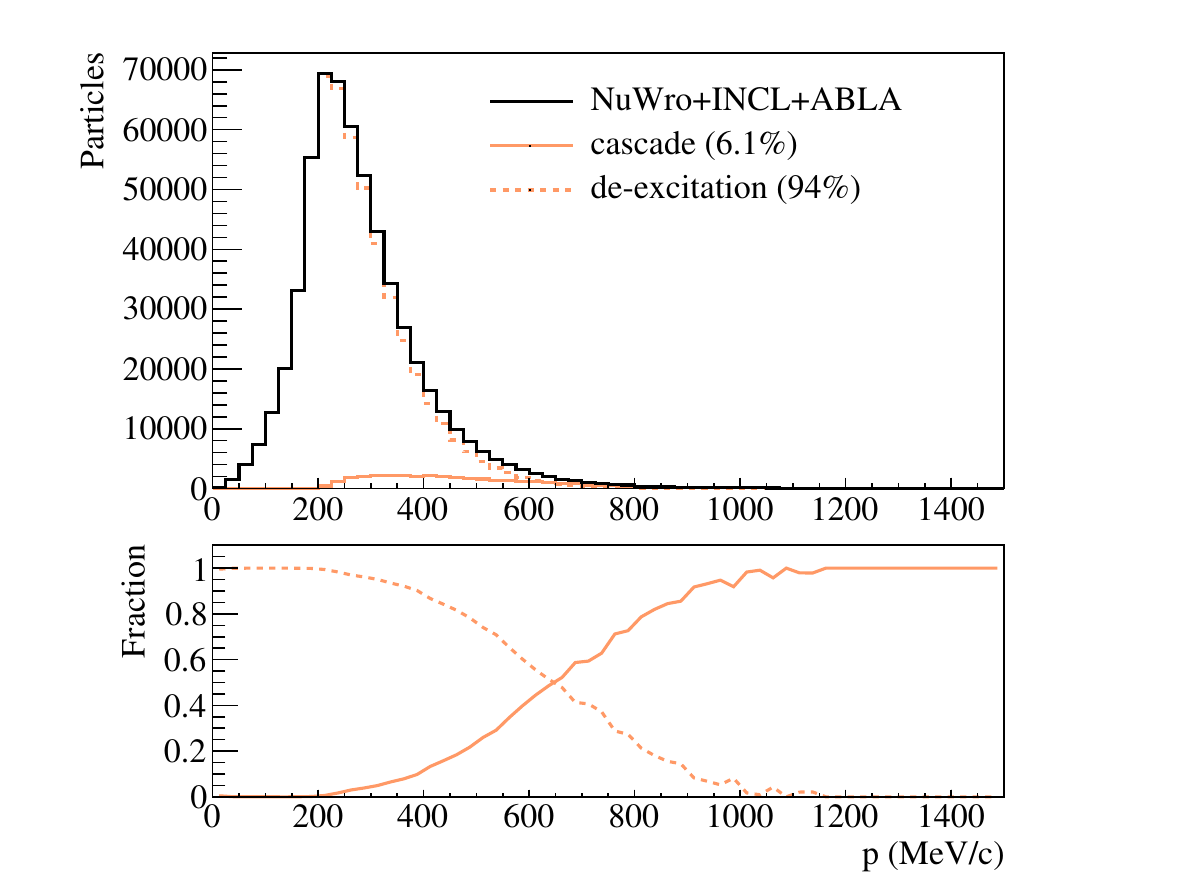} 
                \caption{$\alpha$ particles}
                \label{fig:a-deex-cascade}
            \end{subfigure}
            \caption{Momentum distributions of deuterons (top left), tritons (top right), $^3$He nuclei (bottom left) and $\alpha$ particles (bottom right) using INCL+ABLA FSI, with the contributions from the cascade and de-excitation shown in colour. The fractional contributions of the cascade and de-excitation are also shown for INCL+ABLA FSI, with their overall percentage shown in the legend.}
            \label{fig:clusters-deex-cascade}
        \end{figure*}

        Figures \ref{fig:d-deex-cascade} to \ref{fig:a-deex-cascade} show the momentum distributions of deuterons, tritons, $^3$He nuclei and $\alpha$ particles, respectively, using the INCL+ABLA model. NuWro does not model nuclear cluster production. Deuterons have a significant contribution from the cascade, and deuterons in the higher momentum tail could be visible and identifiable in liquid argon detectors. In contrast almost all the $\alpha$ particles have very low energy, as they are mostly emitted during de-excitation. Tritons and $^3$He nuclei both have a significant contribution from de-excitation and a smaller contribution from the cascade, but are emitted much less often.   
        
    \subsection{Nuclear clusters could impact neutrino energy reconstruction}\label{sect:nue}

        The production of nuclear clusters from both cascade coalescence and nuclear de-excitation is novel when using INCL+ABLA for FSI in NuWro. These particles are heavy and often at low kinetic energy. Since neutrino energy reconstruction is fundamental to neutrino oscillation studies, we investigate the percentage of the neutrino energy that goes into nuclear cluster emission. 

        The neutrino energy is distributed as
        \begin{equation}
        \begin{split}
            E_{\nu} = & E_{nuc} +E_{\mu} + \sum_{i}^{I} T_{p}^{i} + \sum_{j}^{J} T_{n}^{j} + \sum_{k}^{K} T_{c}^{k} \\ & + \sum_{l}^{L} E_{\pi}^{l} + \sum_{q}^{Q} E_{\gamma}^{q},
        \end{split}
        \end{equation}
        where $E_\mu$ is the muon energy, and $T_{x}$ is the kinetic energy of an emitted hadron of type $x$, with $c$ indicating a nuclear cluster. $E_{\pi}^{i}$ and $E_{\gamma}^{i}$ are the energy of the $i^{th}$ produced pion or photon, and $E_{nuc}$ is the missing energy due to nuclear structure, which in the case of emission of $I$ protons, $J$ neutrons and $K$ clusters from the original nucleus is
        \begin{equation}
            E_{nuc} = M_{A'} + Im_p + Jm_n + \sum_k^K m_c^k - M_A.
        \end{equation}
        
        The remnant nucleus has mass number $A' = A - I - J - \sum_k^K A_c^k$, and charge $Z' = Z - I - \sum_k^K Z_c^k$. It is assumed to be in the ground state after FSI since INCL+ABLA models nuclear de-excitation.

\begin{figure}[]
            \centering
            \includegraphics[width=\linewidth]{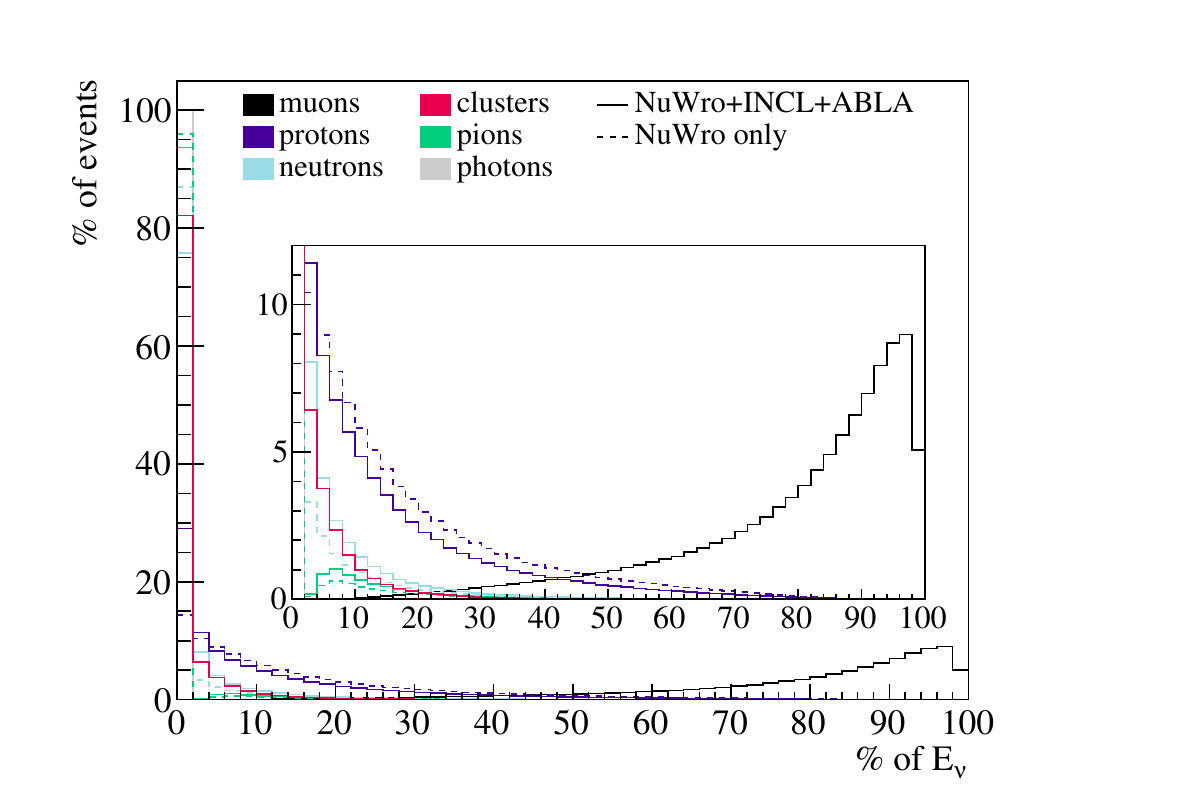} 
            \caption{Distribution of the percentage of CCQE $\nu_\mu$ interactions in the DUNE near detector flux against the fraction of the neutrino energy carried by different final-state particles. The dashed line is NuWro FSI, which does not include nuclear cluster production or de-excitation photons. The solid line is INCL+ABLA FSI. The inset shows the most populated section of the distribution.}
            \label{fig:nue-fractions}
        \end{figure}

        Figure \ref{fig:nue-fractions} shows the percentage of the neutrino energy distributed into different final state particles, comparing FSI from NuWro only and NuWro+INCL+ABLA. For completeness on the full neutrino energy, the lepton energy is shown: the distribution for muons is identical since the initial neutrino vertices were identical for both FSI models. In INCL+ABLA, the proportion of neutrino energy in final-state protons is less than in NuWro, since stronger FSI reduces the energy of the leading proton, transferring that energy to other particles. In contrast, neutrons and pions can only be produced by FSI or de-excitation in CCQE interactions, so carry more of the neutrino energy in INCL+ABLA than in NuWro. Nuclear clusters carry less energy than protons, but a comparable amount to neutrons.

\begin{figure}[]
            \centering
            \includegraphics[width=\linewidth]{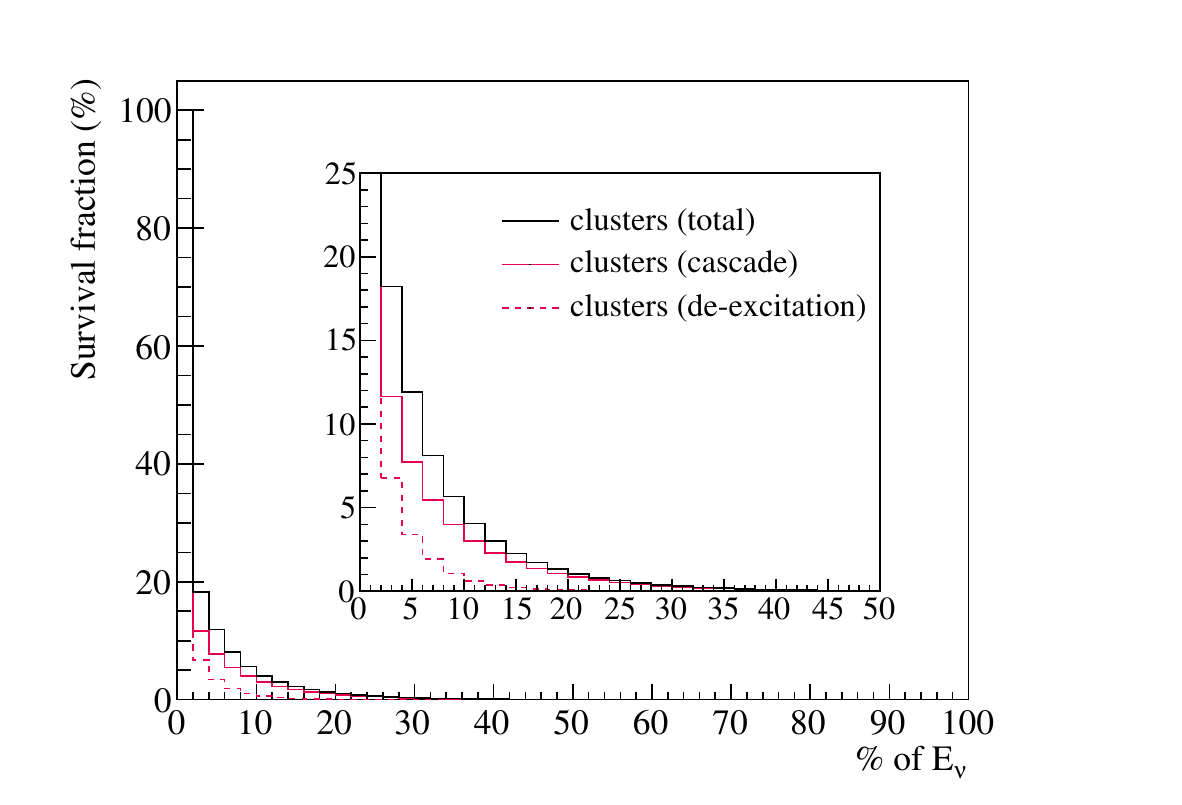} 
            \caption{A survival distribution of nuclear clusters and the fraction of neutrino energy they carry for CCQE $\nu_\mu$ interactions in the DUNE near detector flux. The y-axis is percentage of events where nuclear clusters carry X\% or more of the neutrino energy, with the inset showing the most populated section of the distribution. The breakdown into nuclear clusters from cascade coalescence and nuclear clusters from de-excitation is also shown.}
            \label{fig:nue-fractions-clusters}
        \end{figure}

        To show the proportion of events where nuclear clusters carry away a significant fraction of the neutrino energy, Figure \ref{fig:nue-fractions-clusters} shows the survival distribution: if a bin's lower edge is X\%, each bin shows the fraction of events containing X\% or more of the neutrino energy. The bin width is 2\%, so more than 18\% of CCQE interactions have 2\% or more of the neutrino energy carried away by nuclear clusters, and just over 4\% of events have more than 10\% of the neutrino energy carried away by nuclear clusters.  

       In simulating these events several key assumptions were made. The struck nucleon is swapped to the nucleon closest in momentum, and we calculate an initial remnant excitation energy from NuWro to pass to the INCL code. Here we vary these assumptions with four variation samples, each also containing the same 1 million CCQE $\nu_\mu$ vertices, but with a modified INCL interface:
        
        \begin{itemize}
            \item Swap the NuWro struck neutron to a random INCL neutron, and in the case of SRCs the struck proton is also randomly chosen,
            \item Swap the NuWro struck neutron to the closest INCL neutron based on closest in radius, and in the case of SRCs the struck proton is chosen to be closest in radius to the struck neutron,
            \item Apply the same initial remnant energy correction, except set $E^{*}$ = 0,
            \item Do not apply any energy correction to the initial remnant nucleus.
        \end{itemize}

\begin{figure}[]
            \centering
            \includegraphics[width=\linewidth]{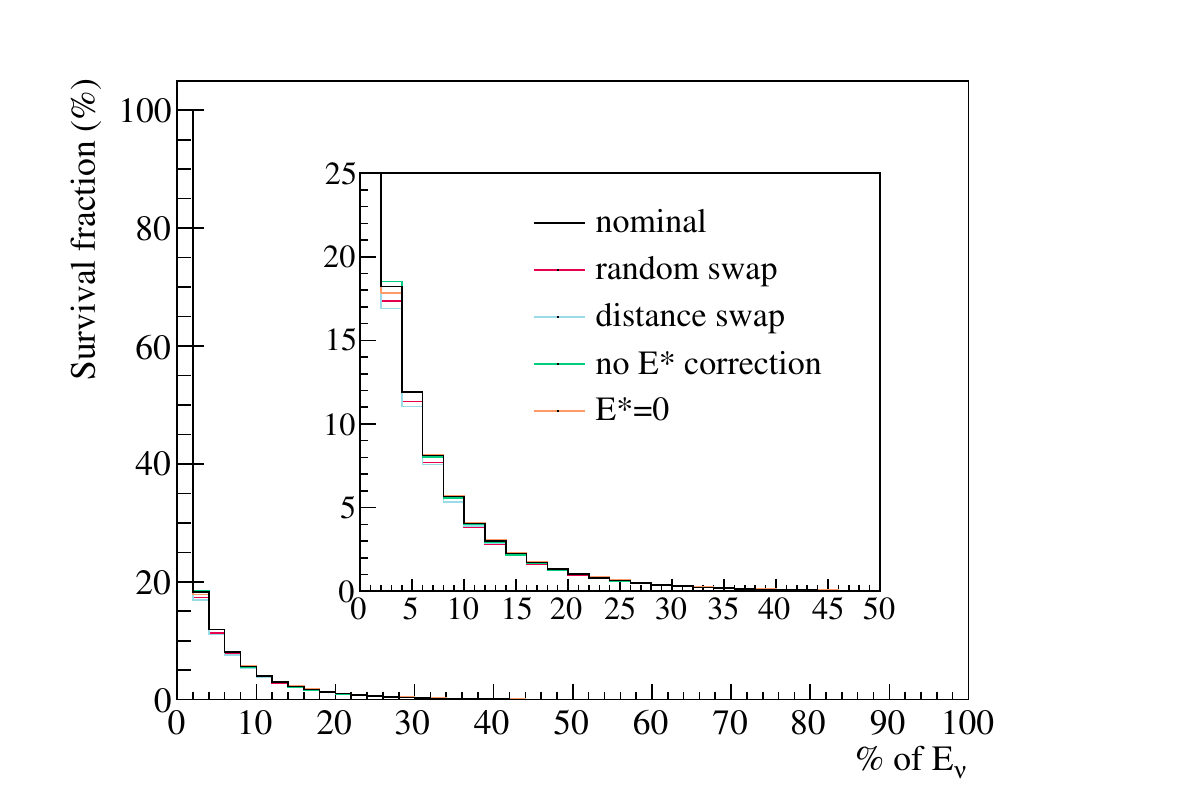} 
            \caption{A survival distribution of nuclear clusters and the fraction of neutrino energy they carry for CCQE $\nu_\mu$ interactions in the DUNE near detector flux. The y-axis is percentage of events where nuclear clusters carry X\% or more of the neutrino energy, with the inset showing the most populated section of the distribution. Different variation samples are shown to highlight the impact of several key assumptions in our analysis.}
            \label{fig:nue-fractions-clusters-bias}
        \end{figure}

        The effect of each of these variations on the percentage of neutrino energy carried away by nuclear clusters is shown in Figure \ref{fig:nue-fractions-clusters-bias}. There are some small variations: where the remnant energy is not adjusted, nuclear clusters carry slightly more energy, and where the initial remnant excitation energy is set to zero, nuclear clusters carry slightly less. Changing the mechanism for swapping the struck nucleon(s) also slightly reduces the energy carried by nuclear clusters. Overall, the differences we observe are small compared to the precision of the study; in all cases nuclear clusters carry more than 2\% of the neutrino energy in more than 16\% of events.
        
    \subsection{Nuclear clusters in SBND}\label{sect:SBND}

\begin{figure}[]
            \centering
            \includegraphics[width=\linewidth]{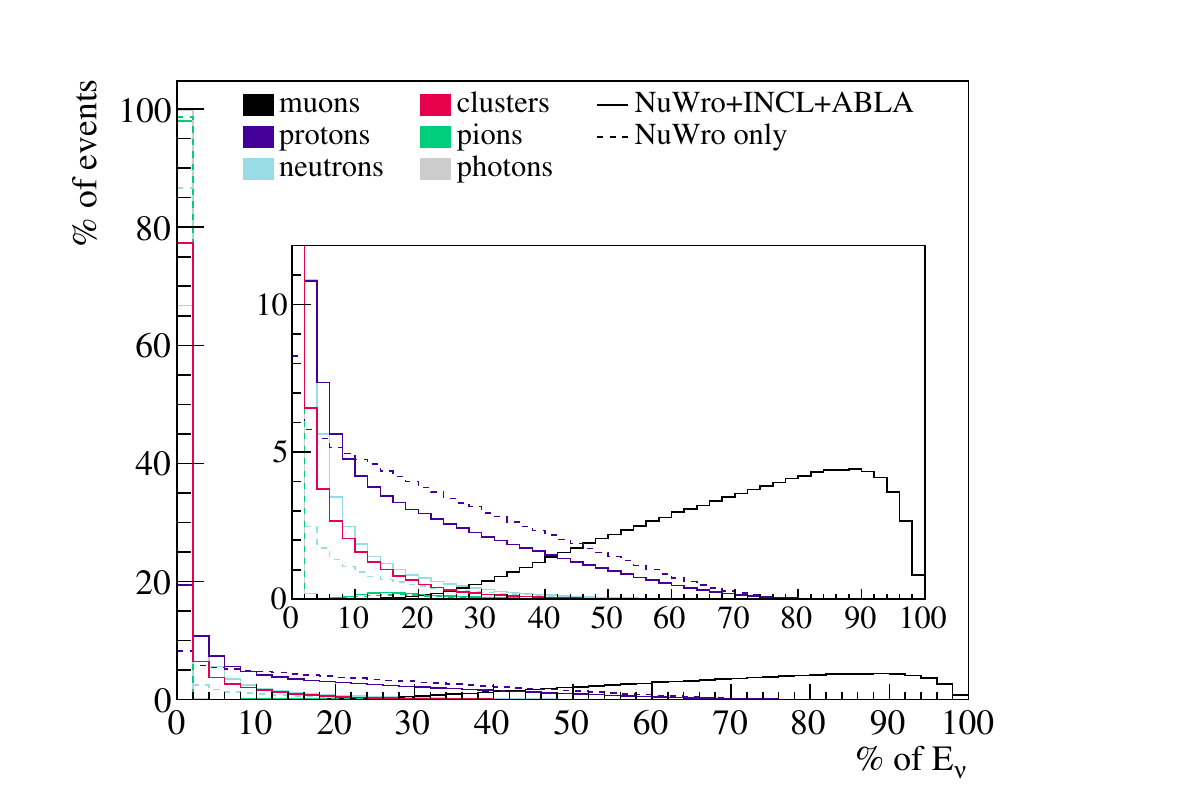} 
            \caption{Distribution of the percentage of CCQE $\nu_\mu$ interactions in the SBND flux against the fraction of the neutrino energy carried by different final-state particles. The dashed line is NuWro FSI, which does not include nuclear cluster production or de-excitation photons. The solid line is INCL+ABLA FSI.}
            \label{fig:nue-fractions-SBND}
        \end{figure}

\begin{figure}[]
            \centering
            \includegraphics[width=\linewidth]{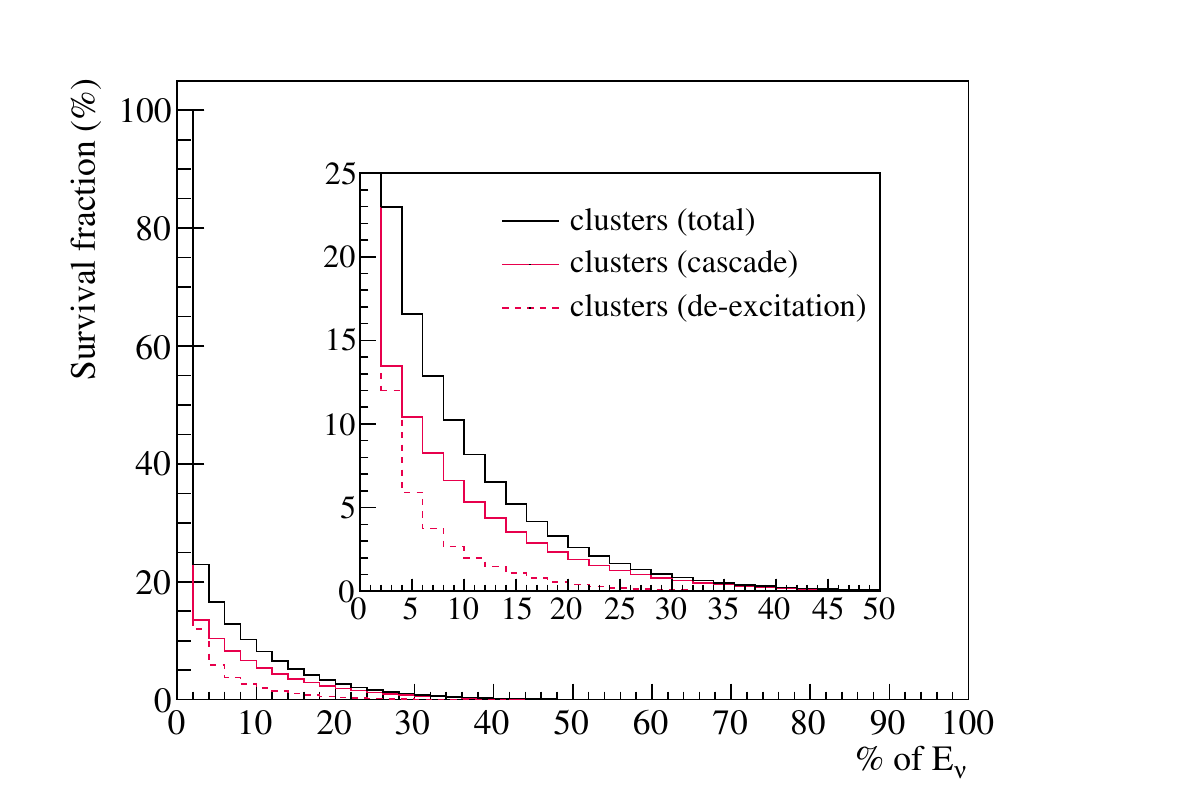} 
            \caption{A survival distribution of nuclear clusters and the fraction of neutrino energy they carry for CCQE $\nu_\mu$ interactions in the SBND flux. The y-axis is percentage of events where nuclear clusters carry X\% or more of the neutrino energy, with the inset showing the most populated section of the distribution. The breakdown into nuclear clusters from cascade coalescence and nuclear clusters from de-excitation is also shown.}
            \label{fig:nue-fractions-clusters-SBND}
        \end{figure}

        SBND currently has the world's largest neutrino-argon interaction dataset, in the Booster Neutrino Beam flux, which peaks at just over 0.5 GeV \cite{abratenko_sampling_2026, acciarri_measurements_2026}. Since the flux peaks at lower energy than the DUNE near detector flux, CCQE interactions are more dominant, comprising 40\% of $\nu_\mu$ interactions. With the same detector technology as DUNE, SBND could be sensitive to nuclear clusters and be a useful constraint on FSI and de-excitation effects ahead of DUNE. Figure \ref{fig:nue-fractions-SBND} shows the same study as the previous section for 1 million $\nu_\mu$ CCQE interactions on argon nuclei in the SBND flux. The lower energy flux changes the shape of the muon distribution, with an overall larger fraction of the neutrino energy carried by the muon. Similarly, because the flux is lower energy, pions are less likely to be produced during FSI, and nuclear clusters, if produced, carry more of the neutrino energy. This can be seen in Figure \ref{fig:nue-fractions-clusters-SBND}, where nuclear clusters carry away 2\% or more of the neutrino energy in nearly 23 \% of events, 5 \% more than DUNE. This means SBND could be an ideal testbed to probe these processes.  

\section{\label{sect:discussion} Discussion}

    INCL+ABLA introduces two new processes to FSI modelling in neutrino interactions when compared to NuWro: nuclear cluster production by cascade coalescence and nuclear de-excitation.  

    In Section \ref{sect:channels}, NuWro and INCL+ABLA predict different particle types and multiplicity. In particular INCL+ABLA predicts emission of more nucleons or clusters of nucleons, with a resulting overall shift to lower leading proton momentum, and a peak at low leading proton momentum due to protons from de-excitation. The 5 MeV kinetic energy or $\sim$100 MeV/c threshold expected in the upcoming gaseous argon time projection chamber at the DUNE near detector complex \cite{abud_deep_2021} would be able to distinguish between NuWro and INCL+ABLA at low leading proton momentum. The current proton identification threshold in LArTPCs of 35 MeV kinetic energy or $\sim$260 MeV/c momentum in MicroBooNE \cite{abratenko_inclusive_2024} would not resolve the low momentum peak, but could still distinguish the shape difference at higher momentum. To compare to the extensive existing MicroBooNE cross section data, a future development of the NuWro-INCL interface will require a full implementation of vertices beyond CCQE to make full experimental predictions.

    In Sections \ref{sect:channels} and \ref{sect:spectra}, we show that the number of nuclear clusters predicted by INCL+ABLA is non-trivial. De-excitation contributes to low-momentum particles, which may be difficult to distinguish as contributions to vertex activity in LArTPCs. We find that cascade coalescence emits particles with a distribution extending to much higher momentum, and in particular the high-momentum tail of the deuteron momentum distribution is well into the regime where they should be distinguishable and identifiable tracks in liquid argon. Indeed, deuteron candidates are identified in a study of electron recombination in ArgoNeuT \cite{acciarri_study_2013}. Experimental data is needed to constrain the predictions of the NuWro+INCL+ABLA model: extensive $\nu_\mu$ CC cross-section measurements involving protons have been made by the MicroBooNE experiment \cite{microboone_collaboration_measurement_2024, abratenko_inclusive_2024, abratenko_first_2024, abratenko_measurement_2020}, but the possibility of tracks that are more highly ionising than protons is not considered.  The particle identification techniques in Ref. \cite{the_microboone_collaboration_calorimetric_2021} could be extended to nuclear cluster candidates, alongside the PIDA algorithm of Ref. \cite{acciarri_study_2013}, to be used both as a veto for analyses identifying protons, and to allow for exclusive measurements of nuclear cluster emission.  

    Finally in Sections \ref{sect:nue} and \ref{sect:SBND}, our simulations show that accurate modelling, identification and energy reconstruction of nuclear clusters could be critical to better neutrino energy reconstruction in both SBND and DUNE. The energy distribution of at least 16\% of simulated $\nu_\mu$ CCQE events in the DUNE near detector flux is affected by more than 2\% by the introduction of cascade coalescence and nuclear de-excitation, even when varying the simulations to account for possible biases in the modelling. With INCL+ABLA, these are not rare processes and should be accounted for. 
        
\section{\label{sect:conclusion}Conclusions}

    In this study, we analyse FSI modelling in CCQE $\nu_\mu$ interactions with argon nuclei. We compare NuWro FSI to the intranuclear cascade model INCL coupled to the de-excitation model ABLA, leveraging decades of theory-experiment comparisons in nuclear physics to attempt to better quantify similar intranuclear processes in the context of neutrino physics. INCL+ABLA introduces two distinct new processes to FSI modelling: cascade coalescence and nuclear de-excitation. We find that at the neutrino energies expected at DUNE, these new processes have a significant impact on neutron and proton momentum distributions and multiplicity when compared to NuWro. We quantify the production of nuclear clusters in neutrino interactions on argon, showing they have non-trivial production rates and momenta, and in more than 16\% of events in the DUNE near detector carry more than 2\% of the neutrino energy. 

\begin{acknowledgments}
    We are very grateful to A. Ershova for the valuable discussions related to this work. We additionally thank J. T. Sobczyk for the helpful information regarding NuWro. A.B. acknowledges support by grant \#63132 from the John Templeton Foundation, as recipient of an Enrico Fermi Fellowship awarded through the Center for SpaceTime and the Quantum. The opinions expressed in this publication are those of the author(s) and do not necessarily reflect the views of the respective funding body. R.D.B. and H.P. are supported by the National Science Center, Poland under grant UMO-2021/41/B/ST2/02778. We acknowledge the support of CEA and of the Horizon Europe Marie Sklodowska-Curie Staff Exchange project JENNIFER3 grant 10118313. This manuscript has been authored by Fermi Forward Discovery Group, LLC under Contract No. 89243024CSC000002 with the U.S. Department of Energy, Office of Science, Office of High Energy Physics. This work reflects the views of the authors and not those of the DUNE or SBND collaborations.
\end{acknowledgments}

\bibliography{main}

\clearpage

\end{document}